\documentclass[10pt,journal,onecolumn]{IEEEtran}

\usepackage{amsmath,amssymb,amsthm,mathtools,bm}
\usepackage{enumitem}
\usepackage{xcolor}

\usepackage[hidelinks]{hyperref}
\usepackage{cleveref}

\usepackage{tikz}
\usetikzlibrary{arrows.meta, positioning, calc}

\newtheorem{theorem}{Theorem}
\newtheorem{lemma}[theorem]{Lemma}

\theoremstyle{remark}
\newtheorem{remark}[theorem]{Remark}
\theoremstyle{definition}
\newtheorem{definition}[theorem]{Definition}

\newcommand{\bu}{\mathbf u}
\newcommand{\bv}{\mathbf v}
\newcommand{\be}{\mathbf e}
\newcommand{\bx}{\mathbf x}
\newcommand{\by}{\mathbf y}
\newcommand{\bz}{\mathbf z}
\newcommand{\bs}{\mathbf s}
\newcommand{\bw}{\mathbf w}
\newcommand{\E}{\mathbb E}

\newcommand{\R}{\mathbb R}

\newcommand{\cV}{\mathcal V}

\newcommand{\cK}{\mathcal K}
\newcommand{\cJ}{\mathcal J}
\newcommand{\cN}{\mathcal N}
\newcommand{\cA}{\mathcal A}
\newcommand{\KL}{D_{\mathrm{KL}}}
\newcommand{\W}{W_2}
\newcommand{\norm}[1]{\left\lVert #1 \right\rVert}
\newcommand{\ip}[2]{\left\langle #1,#2 \right\rangle}
\newcommand{\ind}{\mathbf 1}

\DeclareMathOperator{\Cov}{Cov}
\DeclareMathOperator{\Vol}{Vol}
\DeclareMathOperator{\Unif}{Unif}

\newcommand{\indep}{\perp \!\!\! \perp}

\allowdisplaybreaks[2]

\begin{document}

\title{
    Perception-Aware Structured Coding for Gaussian Source with Limited Common Randomness
}
\author{Likun Cai, Jun Chen and Ashish Khisti
    \thanks{Likun Cai and Ashish Khisti are with the Department of
    Electrical and Computer Engineering, University of Toronto,
    Toronto, ON, Canada
    (e-mail: likun.cai@mail.utoronto.ca; akhisti@ece.utoronto.ca).}%
    \thanks{Jun Chen is with the Department of Electrical and
    Computer Engineering, McMaster University,
    Hamilton, ON, Canada
    (e-mail: chenjun@mcmaster.ca).}%
}

\maketitle

\begin{abstract}
We study structured coding of an i.i.d. Gaussian source under constraints on communication rate ($R$), common randomness rate ($C$), mean-squared distortion ($D$), and normalized squared Wasserstein-$2$ perception ($P$). 
Previous work~\cite{lei} studied lattice-transform coding for Gaussian distortion-rate-common randomness-perception (DRCP) tradeoff, with optimality guarantees for unlimited common randomness and for the perfect-perception $(P=0)$ limit without common randomness. 
Its quantized-shared-dither (QSD) construction for finite common randomness does not have an asymptotic optimality guarantee.
In this work, we construct a nested-lattice coding scheme with an interpolation-based decoder, which interpolates between the MMSE estimate and a perception-aware generator. 
We prove that the proposed coding scheme attains the Gaussian DRCP function under limited common randomness rate constraint. 
Moreover, we show that a common nested-lattice quantizer supports a simplified decoder design, 
which uses an affine reconstruction from the received lattice point and independent uniform noise, followed by interpolation. 
The inverse construction provides exact Gaussian output at the perfect-perception endpoint. 
The uniform-noise construction attains this endpoint asymptotically and avoids potentially heavy posterior sampling and marginal correction.
\end{abstract}




\section{Introduction}
Lossy source coding compresses a source sequence $X^n$ into a message from which the decoder produces a reconstruction $\hat X^n$. Under squared-error distortion, reconstruction accuracy is measured by $\E[\|X^n-\hat X^n\|^2]/ n$.
For an i.i.d. source with marginal distribution $p_X$, the asymptotic minimum distortion at communication rate $R$ is characterized by Shannon's distortion-rate function,
\begin{equation*}
    D(R)\triangleq
    \inf_{p_{\hat X\mid X}:\,I(X;\hat X)\le R} \E[\|X - \hat X\|^2].
\end{equation*}
This criterion compares a reconstruction with its source realization. It does not, by itself, require the reconstruction distribution to resemble the source distribution. Perception-aware lossy coding introduces an additional distributional constraint, leading to the rate-distortion-perception tradeoff~\cite{blau}, i.e.,
\begin{equation*}
\begin{aligned}
    D(R, P) \triangleq & \inf_{p_{\hat X\mid X}} \E[\|X - \hat X\|^2] \\
    & \mathrm{s.t.} \; I(X;\hat X)\le R, \\
    & \quad\;\; \phi(p_X, p_{\hat X}) \le P.
\end{aligned}
\end{equation*}
The perception constraint can be imposed on individual source symbols or on the joint distribution of an entire block. The latter also controls dependence among reconstructed symbols and makes the amount of common randomness shared by the encoder and decoder relevant to the tradeoff~\cite{wagner,qu}. In this work, we use normalized squared Wasserstein-$2$ distance to measure perception and quantify the common randomness by the size of a shared seed $K\in\cK$, independent of $X^n$. 
Specifically, the perception measure can be written as
\begin{equation*}
    \frac 1n \phi(p_{X^n}, p_{\hat X^n}) = \frac1n W_2^2(p_{X^n},p_{\hat X^n}) \triangleq \frac 1n \inf_{\mu \in \Pi(p_{X^n}, p_{\hat X^n})} \E_{\mu}[\|X^n - \hat X^n\|^2].
\end{equation*}
At a fixed blocklength, $P = 0$ requires the reconstruction to have exactly the source distribution. 
For prescribed communication, common-randomness, and perception budgets $(R,C,P)$, the minimum asymptotic distortion is denoted by $D(R,C,P)$.

For information theoretic perspective, Qu \emph{et al.}~\cite{qu} characterized this distortion-rate-common-randomness-perception (DRCP) function and evaluated it explicitly for Gaussian sources. Their characterization involves two couplings with a common representation marginal: one supports source estimation at information rate $R$, while the other supports perceptual generation at information rate $R+C$. An interpolation decoder connects the two tasks. Hussein \emph{et al.}~\cite{hussein} developed constructive guidelines based on this characterization, including structured quantization schemes. These results identify the target tradeoff and suggest how a coding architecture should use its communication and randomness resources.

For practical coding scheme, lattice transform coding provides a way to incorporate structured vector quantization into neural compression~\cite{ltc}. Lei \emph{et al.}~\cite{lei} extended this approach to perception-aware compression using shared, private, and quantized shared dithers. Their Gaussian optimality guarantees cover unlimited common randomness and the perfect-perception limit without common randomness. They also proposed quantized-shared-dither lattice transform coding (QSD-LTC) for finite common randomness, but its asymptotic optimality analysis remains open. For a finite collection of shifted quantizers, the independent-noise identity associated with continuous dithering is unavailable, so the induced lattice probabilities and reconstruction distribution require a separate analysis.

In this work, we construct nested-lattice codes that attain $D(R,C,P)$ for an i.i.d. Gaussian source, every $0<R<\infty$, $0\le C<\infty$, and $P\ge0$. A shared seed selects an operational lattice coset, and two decoder designs use the resulting representation. The first samples from a virtual fine-lattice posterior, applies a marginal correction, and interpolates with the MMSE estimate. 
It provides exact Gaussian output at the perfect-perception endpoint. 
The second simplified decoder scales the received lattice point, adds independent uniform noise, and interpolates directly with the lattice point. Either Voronoi-cell noise or uniform-ball noise attains the same asymptotic tradeoff.
The proof uses quantization-good nested lattices~\cite{zam, oe} and a design translation drawn uniformly from a fine-lattice cell. Translation averaging first supplies the required rate and coupling-cost bounds. We then prove that a randomly drawn translation satisfies all performance requirements simultaneously with probability tending to one. Fixing such a translation yields a deterministic code parameter and consumes no operational common randomness. 

\section{Problem Setup and Literature Review}\label{sec:sys-model-and-limits}
\subsection{Fundamental Limits for DRCP}
Let $X^n$ be an i.i.d. source with marginal distribution $X \sim p_X$ and $X \in \mathcal X \subseteq \R^d$. 
We assume $\E[\|X\|^2] < \infty$. 
A length-$n$ perception-aware lossy source coding system consists of (possibly stochastic) encoder and decoder:
\begin{equation*}
    f^n: \R^{d\times n} \times \cK \to \cJ, \qquad g^n: \cJ \times \cK \to \R^{d\times n},
\end{equation*}
where $J \in \cJ$ denotes the encoder message, $K\in \cK$ denotes the common randomness shared by encoder and decoder and independent of source. 
Hence $X^n - (J, K) - \hat{X}^n$ forms a Markov chain. 

For each seed value $k$, the encoder uses a binary prefix code for $J$ with lengths $l_k(J)$. 
The decoder knows $k$, so different seeds may use different prefix codes. 
For the given source $X$, a rate-common-randomness-distortion-perception tuple $(R, C, D, P)$ is asymptotically achievable, if for all sufficiently large blocklength $n$, there exists a length-$n$ perception-aware lossy coding system such that:
\begin{equation}
\begin{gathered}
    \frac{1}{n} \E[l_K(J)] \le R, \qquad \frac{1}{n} \log_2 |\cK| \le C, \\
    \frac{1}{n} \E[\|X^n - \hat{X}^n\|^2] \le D, \qquad \frac{1}{n} W^2_2(p_{X^n}, p_{\hat{X}^n}) \le P.
\end{gathered}
\end{equation}
For a given tuple $(R, C, P)$, $D(R, C, P)$ denotes the infimum of all achievable distortions. 
Here entropies and mutual informations are measured in bits, whereas relative entropy is measured in nats. 
Let $\mathcal P(\mathbb R)$ denote the probability measures on $\mathbb R^d$ with finite second moment. 
\begin{theorem}\label{thm:fundamental-limits}
$D(R, C, P)$ admits the following single-letter characterization~\cite{qu}:
\begin{align}
    D(R, C, P) \triangleq & \min_{ p_{\tilde{X}} \in \mathcal P(\R^d); \mu, \nu \in \Pi(p_X, p_{\tilde X}) } \E_{\mu} [\|X - \tilde X\|^2] + \left[ \left( \sqrt{\E_{\nu} [\| X - \tilde X\|^2] } - \sqrt{P} \right)_+ \right]^2  \label{eq:drcp-function-1} \\
    & \mathrm{s.t.} \quad I_{\mu}(X; \tilde X) \le R, \label{eq:drcp-function-2} \\ 
    & \quad \;\;\;\;\; I_{\nu}(X; \tilde X) \le R+C, \label{eq:drcp-function-3} \\
    & \quad \;\;\;\;\; \E_{\mu} [X \mid \tilde X] = \tilde X \; (\mu\text{-}\mathrm{a.s.}). \label{eq:drcp-function-4}
\end{align}
\end{theorem}
\begin{remark}
The couplings $\mu$ and $\nu$ share the representation marginal $p_{\tilde X}$ but serve different roles: $\mu$ describes source estimation at rate $R$, whereas $\nu$ describes perceptual generation at total rate $R+C$.
The second term is the residual cost after interpolation toward the generator.
General coding constructions are studied in~\cite{qu,hussein}. 
Here we aim to develop structured codes.
\end{remark}

\paragraph{Gaussian source.} Let $X^n \sim \cN(0, \sigma^2I_n)$ be an i.i.d. Gaussian source. 
For $\sigma^2 > 0$, define the Gaussian density 
$g_{\sigma^2,n}(\mathbf x)= (2\pi \sigma^2)^{-n/2} \exp ( - \norm{\mathbf x}^2 / 2\sigma^2 )$.
For such a Gaussian source, the optimization problem $D(R, C, P)$ in \cref{eq:drcp-function-1,eq:drcp-function-2,eq:drcp-function-3,eq:drcp-function-4} admits an explicit characterization. 
Define
\begin{equation}
\begin{gathered}
    q \triangleq \sigma^2(1 - 2^{-2R}), \qquad
    d_0(R)    \triangleq \sigma^2 2^{-2R}, \qquad 
    d_1(R, C) \triangleq \sigma^2 + q - 2\sigma^2\sqrt{(1 - 2^{-2R})(1 - 2^{-2(R+C)})},
    \label{eq:gauss-parameters}
\end{gathered}
\end{equation}
Then the Gaussian DRCP function under limited common randomness can be characterized as:
\begin{equation}
    D(R,C,P) = d_0(R) + \left[ \left( \sqrt{d_1(R, C)} - \sqrt P \right)_+ \right]^2. \label{eq:target}
\end{equation}
This is the scalar Gaussian specialization of the quadratic-Wasserstein RDP characterization, which is given in \cite[Theorem 2]{qu}, also recorded in \cite[Eq. (65)]{hussein}. 
Such a construction can be explained by two Gaussian couplings. 
For $R > 0$, those parameters arise from two separate Gaussian couplings with the same $U$ marginal distribution:
\begin{align}
    \textit{Operational coupling}: &\; U = \alpha X + Z_1, \quad \text{with } Z_1 \sim \mathcal N\left(0, \; \sigma^2_{Z_1} \right), \label{eq:gaussian-operational-coupling} \\
    \textit{Virtual coupling}:     &\; U = \beta  Y + Z_2, \quad \text{with } Z_2 \sim \mathcal N\left(0, \; \sigma^2_{Z_2} \right), \label{eq:gaussian-virtual-coupling}
\end{align}
where $\sigma^2_{Z_1} = q\cdot 2^{-2R}$, $\sigma^2_{Z_2} = q\cdot 2^{-2(R+C)}$, and the scale factors are
\begin{equation}
    \alpha \triangleq 1 - 2^{-2R}, \quad \beta \triangleq \sqrt{(1 - 2^{-2R})(1 - 2^{-2(R+C)})}. 
    \label{eq:gauss-gain-parameters}
\end{equation}
Here, $X, Y \sim \mathcal N(0, \sigma^2)$ are independent and follow the same Gaussian source distribution. 
$Z_1, Z_2$ are independent of corresponding sources. 
The two displayed relations specify separate joint distributions. 
In both couplings, $U \sim \mathcal N(0, q)$. 
It can be verified that
\begin{equation}
    I(X; U) = R, \quad I(Y; U) = R+C, \quad \E[X \mid U] = U,
\end{equation}
and
\begin{equation}
    \E[\|X - U\|^2] = d_0(R), \quad \E[\|Y - U\|^2] = d_1(R, C).
\end{equation}
These parameters characterize two Gaussian forward channels that can be adopted to get the Gaussian DRCP function. 
In this work, we show that these parameters can be asymptotically reproduced by a nested-lattice coding scheme. 

\subsection{Structured Coding with Lattice Quantization}
\paragraph{Lattice quantization} For a full-rank lattice $\Lambda^{(n)}$ with fundamental Voronoi cell $\cV^{(n)}$,
let $V(\Lambda^{(n)}) \triangleq \Vol(\cV^{(n)})$ denote the cell volume and $u_n(\bx) \triangleq V(\Lambda^{(n)})^{-1} \mathbf 1\{ \bx \in \cV^{(n)} \}$ denote the uniform density on the cell. 
We write $Q_\Lambda(\bx)\in\arg\min_{\lambda\in\Lambda}\|\bx-\lambda\|$ for nearest-neighbor quantization.
Let $E^n \sim u_n$ and define
\begin{equation}
    s_{n} \triangleq \frac1n\E[\norm{E^n}^2], \qquad G(\Lambda^{(n)}) \triangleq \frac{s_n}{V(\Lambda^{(n)})^{2/n}},
    \label{eq:lattice-notation}
\end{equation}
where $G(\Lambda^{(n)})$ denotes the normalized second moment. 
Quantization boundaries are assigned by a fixed measurable, translation-consistent rule. 
This makes the Voronoi translates an actual partition. 
At fixed $n$, we omit dimension superscripts on the lattices and cells. 

For every $0 < \tau_2 < \tau_1$, the quantization-good nested-lattice existence theorem~\cite[Theorem 2]{oe} supplies full-rank lattices $\Lambda^{(n)}_1 \subseteq \Lambda^{(n)}_2$ satisfying
\begin{align}
    \lim_{n\to\infty} V(\Lambda^{(n)}_i)^{\frac{2}{n}} = 2\pi e \tau_i, \qquad \lim_{n\to\infty} s_{i,n} = \tau_i, \qquad \lim_{n\to\infty} G(\Lambda^{(n)}_i) = \frac{1}{2\pi e},
    \label{eq:quantization-goodness}
\end{align}
for $i = 1, 2$. 
Moreover, $G(\Lambda^{(n)}_i) > \frac{1}{2\pi e}$ for all finite $n$. 
For $\tau_1 = \tau_2$, take the two lattices equal to one scaled quantization-good sequence. 
The result is also consistent with \cite[Theorem 8.5.1]{zam}. 
These are geometric existence results, not operational dithering assumptions. 
No channel-coding goodness is required below. 

\paragraph{Lattice transform coding for rate-distortion-perception}
Lei \emph{et al.}~\cite{ltc} introduced lattice transform coding (LTC), which replaces scalar latent quantization in neural compression with lattice vector quantization.
Their subsequent perception-aware framework~\cite{lei} uses shared dither, private dither, and quantized shared dither to accommodate different randomness resources.
For Gaussian sources, shared-dither LTC attains the DRCP tradeoff with unlimited common randomness, while private-dither LTC attains the perfect-perception limit without common randomness.
The latter analysis draws on lattice Gaussian coding~\cite{ling}.

Quantized-shared-dither LTC (QSD-LTC) uses a finite collection of shifts and provides a practical design for limited common randomness, but its asymptotic optimality is not established in~\cite{lei}.
Our construction also uses finitely many lattice cosets. Its analysis couples operational and virtual quantizers and selects a fixed design translation, yielding an optimality guarantee for every finite $C$ without assuming continuous shared dither.

\section{Structured Coding Scheme with Perception-Aware Decoder}\label{sec:construction}
The objective of this section is to construct a perception-aware nested-lattice code that asymptotically attains the optimal distortion limits under communication rate $R$, common-randomness rate $C$, and Wasserstein perception constraint $P$, i.e. the DRCP function characterized in \cref{eq:target}. 

\subsection{Structured Coding Scheme} \label{subsec:code-construction}
\paragraph{Design parameters} Fix a compression rate $0 < R < \infty$ and a common-randomness rate $0 \le C \le \infty$. 
We follow the parameters defined in \cref{eq:gauss-parameters,eq:gauss-gain-parameters}. 
Specifically, $q \triangleq \sigma^2(1 - 2^{-2R})$ represents the target variance of quantized latent, $\alpha$ is the operational scale factor, and $\beta$ is the virtual scale factor. 
$d_0(R)$, $d_1(R, C)$ are the two target costs at $(R, C)$. 
The variance of the scaled Gaussian inputs of two quantization models are $\theta_1 \triangleq \alpha^2\sigma^2$, $\theta_2 \triangleq \beta^2\sigma^2$.
With the parameters defined above, choose the asymptotic second moment factors as
\begin{equation}
    \tau_1 = q \cdot 2^{-2R}, \quad \tau_2 = q \cdot 2^{-2(R + C)}.
\label{eq:targets-cells}
\end{equation}
It can be verified that $\theta_1 + \tau_1 = \theta_2 + \tau_2 = q$.

\paragraph{Nested-lattice quantizer} Consider nested lattice sequences $\Lambda^{(n)}_1 \subseteq \Lambda^{(n)}_2$. 
Let $\mathcal V_i$ denote the fundamental Voronoi cell and $V(\Lambda_i)$ the corresponding volume, for $i= 1,2$. 
For a given rate tuple $(R, C)$, by the quantization-good nested-lattice existence theorem~\cite[Theorem 2]{oe}, we choose the lattice sequences such that:
\begin{equation}
    \lim_{n\to\infty} s_{1,n} = \tau_1, \qquad \lim_{n\to\infty}s_{2,n} = \tau_2, 
\end{equation}
and both are quantization-good, i.e. $\lim_{n\to\infty} G(\Lambda^{(n)}_i) = 1/(2\pi e)$. 
Let 
\begin{align}
    M \triangleq |\Lambda_2^{(n)} / \Lambda_1^{(n)}| = \frac{V(\Lambda_1^{(n)})}{V(\Lambda_2^{(n)})}, \qquad c_n \triangleq \frac{1}{n}\log_2 M.
    \label{eq:seed-size}
\end{align}
Consequently, $\lim_{n\to\infty} c_n = C$. 
Let $\cK \triangleq \{1, \cdots, M\}$ and fix representatives $\bs_1, \cdots, \bs_M \in \Lambda_2^{(n)}$ for $\Lambda_2^{(n)} / \Lambda_1^{(n)}$.
Here $\bs_k$ is a vector representing a coset.
The shared random seed is $K \sim \mathrm{Unif}\{1, \cdots, M\}$ is independent of $X^n$ and selects the coset represented by $\bs_K$. 
If common randomness rate constraint is $C = 0$, choose $\Lambda_1 = \Lambda_2$ and $M = 1$ exactly. 
In addition, we also introduce a fixed design translation $t_n$, which is a key to analyze the achievability performance. 
We now define the following operational and virtual quantizers. 
The virtual quantizer is used only for analysis is not implemented in the coding scheme. 
\begin{itemize}
\item \textit{Operational quantizer.} For a fixed translation $t_n \in \R^n$, use the following quantization form:
\begin{equation}
    L_{t_n} = Q_{\Lambda_1^{(n)} + \bs_K + t_n} (\alpha X^n).
    \label{eq:operational-quantizer}
\end{equation}
Notice that $Q_{\Lambda_1^{(n)} + \bs_K + t_n}(\alpha X^n) = Q_{\Lambda_1^{(n)}}(\alpha X^n - \bs_K - t_n) + \bs_K + t_n$. 
This specifies the operational quantizer. 
The shared random seed $K$ is used to select one coset. 
The encoder then sends the index of $L_{t_n}$ within the selected coset. 
The decoder knows $K, t_n$ and the lattices. 

\item \textit{Virtual quantizer.} Consider a hypothetical Gaussian source $Y^n\sim\cN(0, \sigma^2I_n)$, independent of $(X^n, K)$. Define the following quantization:
\begin{equation}
    L^{\mathrm{v}}_{t_n} = Q_{\Lambda_2^{(n)} + t_n}(\beta Y^n).
\end{equation}
The full fine lattice $\Lambda_2$ defines a virtual quantizer whose posterior distribution will be used to guide the decoder. 
\end{itemize}
\begin{remark}
Since we impose a limited common randomness rate $C \le \infty$, the continuously shared dither used in the crypto lemma~\cite{zam} is unavailable to the operational code. 
The main idea is to introduce a translation $t_n$ to the structured lattice construction. 
For analysis only, we first randomize this translation as $T_n \sim u_{2,n}$, where $u_{2,n}$ is the uniform distribution over the fundamental cell of finer lattice $\Lambda_2$.
Averaged over $T_n$, the quantization can be shown to be equivalent to dithered quantization. 
We then derandomize the construction by analyzing the performance conditioned on the fixed translation. 
We show that there exists a deterministic translation whose DRCP performance is asymptotically as good as \eqref{eq:target}. 
\end{remark}

\paragraph{Structured coding scheme} Consider Gaussian source $X^n\sim \cN(0, \sigma^2 I_n)$ and given constraints $(R, C, P)$. We construct a sequence of full-rank quantization-good nested lattices $\Lambda_1^{(n)} \subseteq \Lambda_2^{(n)}$, a deterministic translation $t_n \in \R^n$, and finite uniform shared seeds $K \in \cK = \{1, \cdots, M\}$, independent of $X^n$ and indexing a representative $\bs_K$ of the quotient $\Lambda_2^{(n)}/\Lambda_1^{(n)}$. 
\begin{itemize}
\item Encoding: The \verb|Encoder| adopts the operational quantizer in \cref{eq:operational-quantizer} and computes
\begin{equation}
    L_{t_n} = Q_{\Lambda_1^{(n)} + \bs_K + t_n}(\alpha X^n), \qquad \alpha = 1 - 2^{-2R}, \label{eq:encoder}
\end{equation}
and losslessly sends the index $J$ of $L_{t_n}$ in the selected coset. 
Denote the code-length by $l_k(j)$ for $K=k$, $J =j$. 

\item Decoding: Upon receiving $L_{t_n}$, the \verb|Decoder| computes MMSE estimate $\tilde X^n = \E[X^n \mid L_{t_n}, K]$, and generates an exact Gaussian vector $\bar X^n \sim \cN(0, \sigma^2 I_n)$ using the stochastic inverse sampler
\begin{equation}
    p_{Z^n | L_{t_n}}( \bz \mid \ell) = \frac{ g_{\sigma^2,n}(\bz) \ind \{\bz \in \cA_{\ell} \} }{ \int_{\bw \in \cA_{\ell}} g_{\sigma^2,n}(\bw) d\bw }, \qquad \text{where } \cA_{\ell} \triangleq \{ \bz: \beta\bz \in \ell + \cV_2 \},
    \label{eq:decoder-inverse-sampler}
\end{equation}
followed by a marginal correction $\bar X^n\sim Q_{t_n}(\cdot\mid Z^n)$.
Here $Q_{t_n}$ is a conditional kernel of an optimal Wasserstein-$2$ coupling between $p_{Z^n}$ and $g_{\sigma^2,n}$. Thus $\bar X^n$ has the exact source marginal. 
For each $P \ge 0$, the \verb|Decoder| reconstructs
\begin{equation}
    \hat X^n = (1 - \lambda(P))\tilde X^n + \lambda(P) \bar X^n, \qquad \lambda(P) \triangleq \left( 1 - \sqrt{ P / d_1(R, C)} \right)_+ \in [0, 1],
    \label{eq:interpolation}
\end{equation}
where $\lambda(P)$ denotes the interpolation coefficient and $d_1(R, C) > 0$ is defined in \cref{eq:gauss-parameters}. 
\end{itemize}

\subsection{Asymptotic Characterization}
\begin{theorem}[Gaussian DRCP characterization]\label{thm:main}
Let $X^n \sim \cN(0, \; \sigma^2I_n)$ be an i.i.d. Gaussian source with $\sigma^2 > 0$. 
For every $0 < R < \infty$, $0 \le C < \infty$ and $P \ge 0$, there exists a sequence of structured coding schemes constructed in Section~\ref{subsec:code-construction} satisfying
\begin{align}
    \lim_{n\to\infty} \frac{1}{n} \E[l_K(J)] &\le R, \\
    \lim_{n\to\infty} \frac1n \log_2|\cK| & \le C, \\
    \lim_{n\to\infty} \frac1n \W^2(p_{\hat X^n}, g_{\sigma^2,n}) & \le P, \\
    \lim_{n\to\infty} \frac1n\E[ \| X^n - \hat X^n\|^2] &= D(R,C,P),
\end{align}
where $\hat X^n$ is generated according to \cref{eq:interpolation}. 
Moreover, if $C = 0$, take $\Lambda^{(n)}_1 = \Lambda^{(n)}_2$ directly. 
\end{theorem}
\begin{proof}
    See Appendix~\ref{app-sec:stochastic-inverse-proof}. 
\end{proof}

The nested-lattice sequence $(\Lambda_1^{(n)}, \Lambda_2^{(n)})$, translation $t_n$, encoder, MMSE estimator for $\tilde X^n$, and perceptual generator for $\bar X^n$ can be chosen independently of perception constraint $P$. 
Only the interpolation coefficient $\lambda(P)$ changes. 
Like QSD-LTC~\cite{lei}, our scheme uses a finite shared seed to select a shifted lattice quantizer. The present nested-lattice construction admits an asymptotic optimality proof for every finite common-randomness rate.
\begin{remark}
The code-design translation is deterministic and is part of the fixed code description.
The proof first randomizes it to obtain translation-averaged bounds, then shows that a uniformly sampled translation satisfies all required performance bounds with probability tending to one.
Fixing such a translation consumes no operational common randomness.
\end{remark}
\begin{remark}
The generator in this coding scheme is a fine-cell lattice posterior followed by a marginal correction whose normalized squared transport cost vanishes.
The correction enforces \emph{exact} perfect perception at each blocklength when $P=0$.
However, such a decoder can be expensive to implement for large $n$.
The next section introduces a decoder with private uniform noise that also asymptotically attains the Gaussian DRCP limits and avoids potentially expensive posterior sampling and marginal correction.
\end{remark}

\section{Simplified Decoder with Private Uniform Noise}
\label{sec:uniform-extension}
The preceding Theorem~\ref{thm:main} uses a two-stage generator to generate a perceptually perfect Gaussian vector, followed by a interpolation to attain the target perception constraint $P \ge 0$. 
We now keep the same nested-lattice sequence and encoder, and construct a simplified decoder that only scales the received lattice point, adds independent private uniform noise, and then interpolates. 
The stochastic inverse sampled output remains an auxiliary distribution in the proof, but the simplified decoder does not sample from it. 
The MMSE estimate is also used only for analysis. 
We further show that this extension still asymptotically attains the Gaussian DRCP function in Section~\ref{sec:sys-model-and-limits}. 

\subsection{Structured Coding Construction}
\label{subsec:uniform-code}
Fix rate constraints $0 < R < \infty$, $0 \le C < \infty$, and retain the parameters in \cref{eq:gauss-parameters,eq:gauss-gain-parameters}. 
We then define the decoder scaling factor
\begin{equation}
    \rho\triangleq \frac{\beta}{\alpha} = \sqrt{\frac{1 - 2^{-2(R+C)}}{1 - 2^{-2R}}}.
    \label{eq:uniform-decoder-parameters}
\end{equation}
Since $2^{-2(R+C)} \le 2^{-2R}$, we have $\rho\ge1$. 
Then we construct the encoder and decoder as:
\begin{itemize}
\item Encoding: The \verb|Encoder| is unchanged in form:
\begin{equation}
    L_{t_n} = Q_{\Lambda_1^{(n)} + \bs_K + t_n}(\alpha X^n), \qquad \alpha = 1 - 2^{-2R},
    \label{eq:uniform-encoder}
\end{equation}
and losslessly transmits the index of $L_{t_n}$ within the coset selected by shared random seed $K \in \cK$.
\item Decoding: Upon recovering $L_{t_n}$, the \verb|Decoder| draws a private noise vector $N^n$, independently of $(X^n,K,L_{t_n})$, and generates
\begin{equation}
    W^n = \rho L_{t_n} + N^n.
    \label{eq:uniform-generator}
\end{equation}
The principal lattice-cell uniform noise choice is
\begin{equation}
    N^n = \alpha^{-1/2}E_2^{n}, \qquad \text{where }E_2^{n} \sim u_{2,n}.
    \label{eq:uniform-private-voronoi}
\end{equation}
We will also show that one may use a uniform ball noise
\begin{equation}
    N^n \sim \Unif\!\left\{B_n\!\left( \sqrt{(n+2)\sigma^2 2^{-2(R+C)}}\right)\right\}, \qquad \text{where } B_n(r)\triangleq\{\bx\in\R^n:\norm{\bx}\le r\}.
    \label{eq:uniform-private-ball}
\end{equation}
The ball noise admits a simple sampler that does not require a lattice operation.
For a given perception budget $P \ge 0$, the \verb|Decoder| then reconstructs
\begin{equation}
    \hat X^{n, \mathrm{u}} = (1 - \lambda(P) ) L_{t_n} + \lambda(P) W^n, \qquad \lambda(P) \triangleq \left( 1 - \sqrt{ P / d_1(R, C)} \right)_+ \in [0, 1],
    \label{eq:uniform-interpolation}
\end{equation}
This interpolation does not compute the MMSE estimate and directly uses the received lattice point $L_{t_n}$. 
\end{itemize}
\begin{remark}
The ideal Gaussian virtual coupling in \cref{eq:gaussian-virtual-coupling} is equivalent to a forward Gaussian channel $U = \beta Y + Z_2$, with $Y \sim \cN(0,\; \sigma^2)$, independent $Z_2 \sim \cN(0,\; \tau_2)$, and $U \sim \cN(0,\; q)$. 
Thus the MMSE estimate for $Y$ is
\begin{align}
    \E[Y \mid U] = \frac{\beta\sigma^2}{q} U = \rho U.
\end{align}
In addition, we have $\E[\|Y - \E[Y\mid U] \|^2] = \sigma^2 - \beta^2\sigma^4 / q = \sigma^2 2^{-2(R+C)}$.
Consequently, the corresponding Gaussian backward channel is $Y = \rho U + G$, where $G \sim \cN(0,\; \sigma^2 2^{-2(R+C)})$ is independent of $U$.
This motivates the affine generator in \cref{eq:uniform-generator}. 
It replace $U$ by the received lattice point and the Gaussian innovation by independent uniform noise. Both noise choices approach $g_{v,n}$ in normalized Wasserstein-$2$ distance, as shown in Appendix~\ref{app-sec:uniform-proof}.
\end{remark}

\subsection{Asymptotic Characterization}
\begin{theorem}[Gaussian DRCP characterization with simplified decoder]\label{thm:uniform-extension}
Let $X^n \sim \cN(0, \; \sigma^2 I_n)$ be an i.i.d. Gaussian source with $\sigma^2 > 0$. 
For every $0 < R < \infty$, $0 \le C < \infty$ and $P \ge 0$, 
there exists a sequence of structured coding schemes constructed in Section~\ref{subsec:uniform-code} satisfying
\begin{align}
    \lim_{n\to\infty} \frac1n \E[l_K(J)] &\le R, \\
    \lim_{n\to\infty} \frac1n \log_2|\cK| &\le C, \\
    \lim_{n\to\infty} \frac1n \W^2 (p_{\hat X^{n,\mathrm u}}, g_{\sigma^2,n}) &\le P, \\
    \lim_{n\to\infty} \frac1n \E[\| X^n - \hat X^{n,\mathrm u} \|^2] &= D(R, C, P). 
    \label{eq:uniform-main-finite-bounds}
\end{align}
where $\hat X^{n,\mathrm u}$ is reconstructed according to \cref{eq:uniform-interpolation}, using either noise choice in \cref{eq:uniform-private-voronoi,eq:uniform-private-ball}.  
\end{theorem}
\begin{proof}
    See Appendix~\ref{app-sec:uniform-proof}.
\end{proof}

\begin{remark}
The simplified decoder uses only the received lattice point and private uniform noise. 
Similarly, its encoder and generator can be chosen independently of $P$. 
Only $\lambda(P)$ changes.
At $P=0$, the reconstruction asymptotically approaches the Gaussian source distribution in normalized Wasserstein-$2$ distance. 
The inverse-sampling construction instead enforces the exact Gaussian marginal at every blocklength.
\end{remark}

\section{Conclusion}
We constructed nested-lattice codes that attain the Gaussian DRCP function for every positive finite communication rate and limited common-randomness. 
The inverse-sampling decoder achieves exact perfect perception through marginal correction, while a simplified decoder with private uniform noise attains the same asymptotic tradeoff. 
Both constructions adapt to different perception budgets by changing only the interpolation coefficient. Future work includes efficient finite-dimensional implementations and performance evaluation in practical compression systems.

Before posting the preprint, the authors were made aware of a concurrent work by Chao Tian~\cite{tian2026nested}, who has resolved the same problem. Both works were obtained with AI assistance, but with different prompts and workflows.


\appendices
\section{Proof of Theorem~\ref{thm:main}}\label{app-sec:stochastic-inverse-proof}
Before we start, we first introduce several necessary analytic tools which will be used in the proof. 
For arbitrary $X^n \sim p_{X^n}$, we use the Gaussian Talagrand transportation inequality \cite{talagrand} and obtain:
\begin{equation}
    \W^2 (p_{X^n}, g_{\sigma^2, n} ) \le 2\sigma^2 \KL ( p_{X^n} \| g_{\sigma^2, n} ).\label{eq:T2}
\end{equation}
In addition, for arbitrary random vectors $X^n \sim p_{X^n}$ and $Y^n \sim p_{Y^n}$ with finite second moments, we introduce the following standard common-Gaussian-smoothing inequality \cite[Remark 5]{pw}:
\begin{equation}
    \KL(p_{X^n} * g_{\sigma^2, n} \| p_{Y^n} * g_{\sigma^2,n} ) \le \frac{1}{2 \sigma^2} \W^2 (p_{X^n}, p_{Y^n}). 
    \label{eq:cg-smoothing}
\end{equation}
\begin{definition}\label{app-def:quantization-good-lattice-items}
For $0 < \tau < \infty $, suppose $\Lambda^{(n)}$ is a sequence of quantization-good lattices with asymptotic second moment $\lim_{n\to\infty} s_n = \tau$. 
Then we define:
\begin{align}
    \varepsilon_n \triangleq \ln(2\pi e G(\Lambda^{(n)})), \qquad \omega_n \triangleq \sqrt{s_n \varepsilon_n} + \left| \sqrt{s_n} - \sqrt{\tau} \right|, \qquad \Phi(x) \triangleq x - 1 - \ln x \quad (x > 0).
\end{align}
\end{definition}
\begin{lemma}[Voronoi noise and Gaussian smoothing]\label{lem:noise}
Consider quantization-good lattice $\Lambda^{(n)}$ in Definition~\ref{app-def:quantization-good-lattice-items} with fundamental Voronoi cell $\cV^{(n)}$. Let $u_n = \Unif\{\cV\}$, then the following hold 
\begin{align}
    \frac{1}{\sqrt{n}} \W(u_n, g_{\tau, n} ) \le \omega_n, \quad 
    \frac1n \KL(u_n* g_{v,n} \| g_{\tau+v,n}) \le \frac{\varepsilon_n}{2} + \frac{1}{2}\Phi\left( \frac{s_n + v}{\tau + v} \right). 
    \label{eq:w-bound-and-gaussian-smoothing-kl}
\end{align}
where $u_n * g_{v,n}$ denotes convolution between $u_n$ and an independent Gaussian density $g_{v,n}$ with $v > 0$. Moreover, 
\begin{gather}
    \lim_{n\to\infty} \frac{1}{\sqrt{n}} \W(u_n, g_{\tau, n} ) = 0, \quad
    \lim_{n\to\infty} \frac{1}{n} \KL(u_n* g_{v,n} \| g_{\tau+v,n}) = 0. \label{eq:convolved-G}
\end{gather}
\end{lemma}
\begin{proof}
Uniform distribution gives $h(u_n)=\log_2 V(\Lambda^{(n)})$, and the Gaussian entropy is $\frac n2 \log_2(2\pi e s_n)$. Then we have:
\begin{align}
    \frac 1n \KL( u_n \| g_{s_n, n} ) 
    = \frac 12 \ln (2\pi e G(\Lambda^{(n)})) = \frac{\varepsilon_n}{2}.
\end{align}
Thus $ \KL( u_n \| g_{s_n, n}) / n \to 0$ as $n \to \infty$, since $G(\Lambda^{(n)}) \to \frac{1}{2\pi e}$. 
Applying Wasserstein distance triangle inequality and Talagrand transportation inequality gives
\begin{align}
    \frac 1n \W^2( u_n, g_{\tau, n}) &\le \frac 1n \left( \W( u_n, g_{s_n, n}) + \W(g_{s_n, n}, g_{\tau, n}) \right)^2 \\
    &\le \frac 1n \left( \sqrt{ 2s_n \KL( u_n \| g_{s_n, n}) } + \sqrt n\; |\sqrt{s_n} - \sqrt\tau| \right)^2 \\
    &= \left( \sqrt{s_n \varepsilon_n } + |\sqrt{s_n} - \sqrt\tau| \right)^2 = \omega_n^2. 
\end{align}
Thus $\W^2( u_n, g_{\tau,n}) / n \to 0$. These prove first part in \cref{eq:w-bound-and-gaussian-smoothing-kl,eq:convolved-G}. 
For the second part, notice that the second moment of convolved density $u_n * g_{v,n}$ is exactly $n(s_n + v)$. 
Then we have
\begin{align}
    \KL(u_n * g_{v,n} \| g_{\tau + v,n} ) &= \KL(u_n * g_{v,n} \| g_{s_n + v, n}) + \int_{\mathbf x} u_n * g_{v,n}(\mathbf x) \ln \frac{g_{s_n+v,n}(\mathbf x)}{ g_{\tau + v, n}(\mathbf x) } d\mathbf x \\
    &\le \frac{n\varepsilon_n}{2} +  \frac n2\left(\frac{s_n+v}{\tau+v}-1-\ln\frac{s_n+v}{\tau+v}\right), \label{eq:convolved-kl-upper-bound}
\end{align}
where \cref{eq:convolved-kl-upper-bound} comes from the data processing inequality for KL divergence, i.e. $\KL( u_n*g_{v,n} \| g_{s_n+v, n}) \le \KL( u_n \| g_{s_n,n})$. 
Thus $ \KL( u_n*g_{v,n} \| g_{\tau + v, n}) / n \to 0$ as $n \to \infty$. 
This completes the proof.
\end{proof}

\subsection{Randomized Translation Analysis}
For fixed translation $t_n$, let $p_{t_n}$ and $v_{t_n}$ denote the mass functions of operational lattice points $L_{t_n}$ and virtual lattice points $L_{t_n}^{\mathrm v}$, respectively.
Both are distributed on $\Lambda_2^{(n)} + t_n$. 
The corresponding discrete entropies here are finite. 
For continuously distributed $T_n \sim u_{2,n}$, define the following continuous convolution densities
\begin{equation}
    f_1 \triangleq g_{\theta_1, n} * u_{1,n},\qquad f_2 \triangleq g_{\theta_2, n} * u_{2,n}.\label{eq:f2f3}
\end{equation}
where $\theta_1 \triangleq \alpha^2\sigma^2$ and $\theta_2 \triangleq \beta^2\sigma^2$ are defined in Section~\ref{subsec:code-construction}.

\begin{lemma}[Translation averaging]\label{lem:translation}
Consider i.i.d. Gaussian source $X^n \sim \cN(0, \sigma^2 I_n)$ with $\sigma > 0$.
For the operational and virtual quantizers defined in Section~\ref{sec:construction}, the following statements hold exactly at every blocklength $n$:
\begin{enumerate}
    \item $f_{L_{T_n}} = f_1$ and $f_{L_{T_n}^{\mathrm v}} = f_2$.
    \item $(X^n, L_{T_n}) \overset d= (X^n,\alpha X^n + E^n_1)$, where $E^n_1 \sim u_{1,n}$ independent of $X^n$. 
    \item For fixed $t_n$ and $\ell\in\Lambda_2^{(n)} + t_n$,  $L_{t_n}$ and $L_{t_n}^{\mathrm v}$ have probability mass functions:
    \begin{equation*}
        p_{t_n}(\ell) = V(\Lambda_2^{(n)})f_1(\ell), \qquad v_{t_n}(\ell) = V(\Lambda_2^{(n)})f_2(\ell).
    \end{equation*}
    \item $\displaystyle 
        \E_{T_n} [\KL(p_{T_n}\|v_{T_n}) ] =\KL(f_1 \| f_2).
    $
    \item $\displaystyle 
        \int H(L_{t_n} \mid K) \, u_{2,n}(t_n) d t_n = h(f_1) - \log_2 V(\Lambda_1).
    $
\end{enumerate}
\end{lemma}
\begin{proof}
As in the nested-lattice construction, all cosets give a disjoint partition
\begin{equation}
    \Lambda_2^{(n)} = \dot{\bigcup}^M_{k=1} (\Lambda_1^{(n)} + \bs_k).
\end{equation}
The finest cells of $\Lambda_2^{(n)}$ partition $\R^n$ up to their lattice boundaries. 
For any nonnegative measurable $F$, Tonelli's theorem and the change of variables $u = \lambda + t_n$ give:
\begin{equation}
    \int_{\cV_2} \sum_{\lambda \in \Lambda_2^{(n)}} F(\lambda + t_n) dt_n = \sum_{\lambda \in \Lambda_2^{(n)}} \int_{\lambda + \cV_2} F(\bu) d\bu = \int_{\R^n} F(\bu) d\bu. 
\end{equation}
\paragraph{Proof of statement 1 and 2} First, consider operational quantizer $\Lambda_1^{(n)}$. 
For a source value $X^n = \bx$ and fixed translation $t_n$. 
A lattice point $\ell \in \Lambda_2^{(n)} + t_n$ is attained only when $K$ selects the unique operational coset $k_{\ell}$. 
Then 
\begin{align}
    \Pr \{ L_{t_n} = \ell \mid X^n = \mathbf x \} 
    &= \Pr \{ L_{t_n} = \ell \mid K = k_{\ell}, X^n = \mathbf x \} p_K(k_{\ell}) \\
    &= \frac 1M \ind\{ \alpha \mathbf x \in \ell + \cV_1 \}. \label{eq:condmass_ope_fixt}
\end{align}
And for any $\cA \subset \R^n$ and random translation $T_n$, we have
\begin{align}
    \Pr \{ L_{T_n} \in \cA \mid X^n = \mathbf x \} 
    &= \frac{1}{M V(\Lambda_2)} \int_{\cV_2} \sum^M_{k=1} \Pr \{ L_{t_n} \in \cA \mid K = k, T_n = t_n, X^n = \mathbf x \} dt_n \\
    &= \frac{1}{V(\Lambda_1)} \int_{\cV_2} \sum^M_{k=1} \sum_{\lambda \in \Lambda_1 + \bs_k} 
    \ind\{ \lambda + t_n \in \cA \} \ind\{ \alpha \mathbf x - (\lambda + t_n) \in \cV_1 \}
    dt_n \\
    &= \frac{1}{V(\Lambda_1)} \int_{\cV_2} \sum_{\lambda \in \Lambda_2} \ind\{ \lambda + t_n \in \cA \} \ind\{ \alpha \mathbf x - (\lambda + t_n) \in \cV_1 \} dt_n \\
    &= \frac{1}{V(\Lambda_1)} \int_{\cA} \mathbf 1\{ \alpha \mathbf x - \bu \in \cV_1 \} d\bu = \frac{1}{V(\Lambda_1)} \int_{\cA} \mathbf 1\{ \bu - \alpha \mathbf x \in \cV_1 \} d\bu.
\end{align}
Thus we have $f_{L_{T_n} \mid X^n}(\bu \mid \bx) = V(\Lambda_1)^{-1} \mathbf 1\{ \bu - \alpha \mathbf x \in \cV_1 \}$.
Integrating the conditional density $f_{L_{T_n} | X^n}$ over $X^n$ yields
\begin{align}
    f_{L_{T_n}}(\bu) &= \int f_{L_{T_n} \mid X^n}(\bu \mid \bx) f_{X^n}(\bx) d\bx \\
    &= \int \frac{1}{V(\Lambda_1)} \ind\{ \bu - \bw \in \cV_1 \} g_{\theta_1,n}(\bw) d\bw = f_1(\bu).
\end{align}
Then we define $E^n_1 \triangleq L_{T_n} - \alpha X^n$. 
Apparently, $E^n_1$ has a uniform density $u_{1,n}$, independent of $X^n$. 
This proves statement 2. 
In addition, we also have the second moment
\begin{equation}
    \frac 1n \E[\|L_{T_n}\|^2] = \frac 1n \E[\| \alpha X^n + E^n_1 \|^2] = \theta_1 + s_{1,n}.
\end{equation}
For the virtual lattice quantizer, there is no shared random seed $K$. 
We can directly apply the crypto lemma in \cite{zam}.
Thus the virtual quantization error is uniform on $\cV_2$, i.e.,
$L^{\mathrm v}_{T_n} = \beta Y^n + E^n_2$ with $E^n_2 \sim u_{2,n}$.
Thus $f_{L^{\mathrm v}_{T_n}} = f_2$ and the second moment $\E[\| L^{\mathrm v}_{T_n} \|^2] = \theta_2 + s_{2,n}$. This completes the proof of statement 1. 
\paragraph{Proof of statement 3} Let $W^n \triangleq \alpha X^n$. 
For fixed translation $t_n$ and $\ell \in \Lambda_2^{(n)} + t_n$, averaging \cref{eq:condmass_ope_fixt} over $W^n$ gives
\begin{align}
    p_{t_n}(\ell) &= \int \Pr \{ L_{t_n} = \ell \mid W^n = \bw \} f_{W^n}(\bw) d\bw \\
    &= \frac 1M \int_{\ell + \cV_1} g_{\theta_1,n}(\mathbf w) d\mathbf w = \frac{V(\Lambda_1^{(n)})}{M} \int_{\mathbf e \in \cV_1} g_{\theta_1, n}(\ell - \mathbf e) V(\Lambda_1^{(n)})^{-1} d\mathbf e \\
    &= V(\Lambda_2^{(n)}) f_1(\ell). 
\end{align}
Similarly, we can also obtain $v_{t_n}(\ell) = V(\Lambda_2^{(n)})f_2(\ell)$. 
Moreover, for operational lattice, the shared random seed conditioned probability mass is
\begin{equation}
    \Pr \{ L_{t_n} = \ell \mid K = k \} = V(\Lambda_1^{(n)}) f_1(\ell) \ind\{\ell \in \Lambda_1^{(n)} + \bs_k + t_n\}.
    \label{eq:randomseed_cond_mass}
\end{equation}
\paragraph{Statement 4.} The bounded cells imply quadratic bounds on the Gaussian convolution log densities, so the integrands below are absolutely integrable. Substituting the above derived two lattice mass functions and then integrating over cell,
\begin{align}
    \E_{T_n}[ \KL(p_{T_n} \| v_{T_n}) ] &= \int_{\cV_2} V(\Lambda_2^{(n)})^{-1} \sum_{\lambda \in \Lambda_2^{(n)}} V(\Lambda_2^{(n)}) f_1(\lambda + t_n) \ln \frac{f_1(\lambda + t_n)}{ f_2(\lambda + t_n)} dt_n \\
    &= \sum_{\lambda \in \Lambda_2^{(n)}} \int_{\cV_2} f_1(\lambda + t_n) \ln \frac{f_1(\lambda + t_n)}{ f_2(\lambda + t_n)} dt_n \\
    &= \int_{\R^n} f_1(\bu) \ln \frac{f_1(\bu)}{f_2(\bu)} d\bu = \KL(f_1 \| f_2).
\end{align}
This proves the statement 4. 
\paragraph{Statement 5.} By the conditional mass function in \cref{eq:randomseed_cond_mass}, we have:
\begin{align}
    H(L_{t_n} \mid K) = \sum^M_{k=1} \frac 1M H(L_{t_n} \mid K = k) 
    = - \sum_{\ell \in \Lambda_2^{(n)} + t_n} p_{t_n}(\ell) \log_2 \left( V(\Lambda_1^{(n)}) f_1(\ell) \right).
\end{align}
Then averaging over $T_n$ further gives
\begin{align}
    \int_{\cV_2} H(L_{t_n} \mid K) u_{2,n}(t_n) dt_n &= - \int_{\cV_2} \sum_{\ell \in \Lambda_2 + t_n} f_1(\ell) \log_2 \left( V(\Lambda_1^{(n)}) f_1(\ell) \right) dt_n \\
    &= -\int_{\R^n} f_1(\bu) \log_2 \left( V(\Lambda_1^{(n)}) f_1(\bu) \right) d\bu \\
    &= h(f_1) - \log_2 V(\Lambda_1^{(n)}). 
\end{align}
This completes the proof. 
\end{proof}
The averaging identities reduce the remaining performance analysis to the two continuous convolution densities.
For the constructed nested-lattice coding scheme, a stochastic inverse sampler is introduced in \cref{eq:decoder-inverse-sampler}. 
Specifically, for a received lattice point $\ell \in \R^n$, define $\cA_{\ell} \triangleq \{ \bz: \beta \bz \in \ell + \cV_2 \}$, we sample from the following conditional density:
\begin{equation}
\begin{aligned}
    f_{Z^n_{t_n} | L_{t_n}}( \bz \mid \ell) = \frac{ g_{\sigma^2,n}(\bz) }{ \int_{\bw \in \cA_{\ell}} g_{\sigma^2,n}(\bw) d\bw } \ind \{\bz \in \cA_{\ell} \}
    = \frac{ g_{\sigma^2,n}(\bz) }{ v_{t_n}(\ell) } \ind \{\bz \in \cA_{\ell} \},
\end{aligned}
    \label{eq:inverse-density}
\end{equation}
where $v_{t_n}(\ell) = V(\Lambda_2^{(n)}) f_2(\ell)$ is the probability mass function of virtual lattice points $L^{\mathrm v}_{t_n}$. 
Thus the virtual inverse sampling is a high-dimensional truncated-Gaussian sampling. 
It is continuous and supported inside one fine lattice cell. 
For the operational quantizer, we feed the actual operational lattice point $L_{t_n}$ into \cref{eq:inverse-density} and use private decoder randomness to sample $Z^n_{t_n}$. 
Moreover, on the support of $L^{\mathrm{v}}_{t_n}$, we will show that this is precisely the posterior density of $Y^n \sim \cN(0, \sigma^2 I_n)$ given $L^{\mathrm{v}}_{t_n} = \ell$. 


\begin{lemma}[Virtual posterior mean]\label{lem:posterior}
Let $Y^n \sim \cN(0, \sigma^2I_n)$ and $E^n \sim \Unif(\cV)$ be independent, with $\cV$ a centered convex symmetric cell. 
Define $U^n \triangleq \beta Y^n + E^n$ for $\beta>0$ and density $f_{U^n}$. 
Define the posterior mean $m(\bu) \triangleq \E[Y^n \mid U^n = \bu]$ using the continuous conditional density. 
Then for all $\bu, \bv \in \R^n$, 
\begin{align}
    m(\bu) &= -\beta \sigma^2 \nabla \ln f_{U^n}(\bu), \label{eq:pm_eq_density_der} \\
    m(\mathbf 0) &= \mathbf 0, \label{eq:pm0_eq_0} \\
    \norm{m(\bu) - m(\bv)} &\le \beta^{-1}\norm{\bu - \bv}, \label{eq:pm_eucnorm_bound} \\
    \left|\ip{\bu}{m(\bu)} - \ip{\bv}{m(\bv)}\right| &\le \beta^{-1} \norm{\bu - \bv} \left(\norm \bu + \norm \bv \right).
    \label{eq:m-lipschitz}
\end{align}
\end{lemma}
\begin{proof}
Write $\theta = \beta^2\sigma^2$. Given $E^n = \be$, the conditional density of $U^n$ is $f_{U^n \mid E^n}(\bu \mid \be) = g_{\theta,n}(\bu - \be)$.
Thus we have the following joint density and marginal density:
\begin{align}
    f_{U^nE^n}(\bu, \be) = \frac{1}{V(\cV)} g_{\theta,n}(\bu - \be) \mathbf 1\{\be \in \cV\}, \qquad f_{U^n}(\bu) = \frac{1}{V(\cV)} \int_{\cV} g_{\theta,n}(\bu - \be) d\be. 
\end{align}
Applying Bayes' rule gives
\begin{equation}
    f_{E^n | U^n}(\be | \bu) = \frac{g_{\theta,n}(\bu - \be) \mathbf1\{\be \in \cV\}}{V(\cV) f_{U^n}(\bu)} = \frac{ g_{\theta,n}(\bu - \be) \mathbf 1\{\be \in \cV\} }{ \int_{\cV} g_{\theta,n}(\bu - \be) d\be }.
    \label{eq:normalized_cond_density}
\end{equation}
This gives the conditional density at every $\bu$.
Notice that $Y^n = \beta^{-1} (U^n - E^n)$. Consequently,
\begin{align}
    m(\bu) &= \E[Y^n | U^n = \bu] \\
    &= \frac{1}{\beta}\left( \bu - \E[E^n | U^n = \bu] \right) = \frac{1}{\beta}\int_{\cV} (\bu - \be) f_{E^n | U^n}(\be | \bu) d\be \\
    &= \frac{1}{\beta V(\cV) f_{U^n}(\bu)} \int_{\cV} (\bu - \be) g_{\theta,n}(\bu - \be) d\be. \label{eq:pm_form}
\end{align}
Differentiating the density $f_{U^n}$ gives
\begin{align}
    \nabla f_{U^n}(\bu) = \nabla \frac{1}{V(\cV)} \int_{\cV} g_{\theta,n}(\bu - \be) d\be = -\frac{1}{\theta V(\cV)} \int_{\cV} (\bu - \be) g_{\theta,n}(\bu - \be) d\be.
\end{align}
Since $f_{U^n}(\bu) > 0$ is positive density, 
\begin{align}
    \nabla \ln f_{U^n}(\bu) &= \frac{\nabla f_{U^n}(\bu)}{f_{U^n}(\bu)} = -\frac{1}{\theta} \int_{\cV} (\bu - \be) \frac{ g_{\theta,n}(\bu - \be) }{V(\cV) f_{U^n}(\bu)} d\be \\
    &= -\frac{1}{\theta} \left( \bu - \E[E^n | U^n = \bu] \right) \\
    &= -\frac{\beta}{\theta} \E[Y^n | U^n = \bu] = -\frac{m(\bu)}{\beta \sigma^2}.
\end{align}
This proves \cref{eq:pm_eq_density_der}. 
Set $\bu = 0$ in \cref{eq:pm_form}. Since $\cV$ is symmetric, we have
\begin{align}
    m(\mathbf 0) &= - \frac{1}{\beta V(\cV) f_{U^n}(\mathbf 0)} \int_{\cV} \be\cdot g_{\theta,n}(- \be) d\be = \mathbf 0. 
\end{align}
This proves \cref{eq:pm0_eq_0}. 
Next we show that:
\begin{equation}
    0 \preceq \nabla m(\bu) \preceq \frac{1}{\beta} I_n. 
    \label{eq:postmean_jacobian_bounds}
\end{equation}
Define $r(\bu) \triangleq \E[E^n | U^n = \bu]$, differentiate the normalized conditional density in \cref{eq:normalized_cond_density}. For almost every $\be \in \cV$,
\begin{align}
    \frac{\partial f_{E^n | U^n}(\be | \bu)}{ \partial u_j } &= f_{E^n | U^n}(\be | \bu)\left[ -\frac{u_j - e_j}{\theta} - \frac{\partial}{\partial u_j} \ln f_{U^n}(\bu) \right] \\
    &= f_{E^n | U^n}(\be | \bu) \frac{e_j - r_j(\bu)}{\theta}.
\end{align}
Therefore,
\begin{align}
    \frac{\partial r_i(\bu)}{\partial u_j} &= \int_{\cV} e_i\frac{\partial f_{E^n | U^n} (\be | \bu)}{\partial u_j} d\be \\
    &= \frac{1}{\theta} \int_{\cV} e_i \left( e_j - r_j(\bu) \right) f_{E^n | U^n}(\be | \bu) d\be \\
    &= \frac{1}{\theta} \left( \E[E_iE_j | U^n = \bu] - r_i(\bu) r_j(\bu) \right) \\
    &= \frac{1}{\theta} \Cov (E_i, E_j | U^n = \bu). 
\end{align}
Differentiating the gradient now yields
\begin{align}
    \nabla m(\bu) &= \nabla \frac{\bu - r(\bu)}{\beta} \\
    &= \frac{1}{\beta} I_n - \frac{1}{\beta} \nabla r(\bu) \\
    &= \frac{1}{\beta} I_n - \frac{1}{\beta\theta} \Cov(E^n | U^n = \bu) \preceq \frac{1}{\beta} I_n. 
\end{align}
Consider $F(\bu, \be) \triangleq g_{\theta, n}(\bu - \be) \mathbf 1\{\be \in \cV\}$. For $F(\bu, \be)$, we have:
\begin{enumerate}
    \item Its support $\R^n \times \cV$ is convex. 
    \item On its support, $\displaystyle \ln F(\bu, \be) = -\frac{n}{2} \ln(2\pi \theta) - \frac{\norm{\bu - \be}^2}{2\theta}$ is concave. 
\end{enumerate}
Therefore $F$ is log-concave. 
Pr\'{e}kop\'{a}'s marginalization theorem~\cite{prekopa} states that log-concavity is preserved under marginalization (integration over a subset of variables). 
Applying it to $F$, then $f_{U^n}(\bu) = \frac{1}{V(\cV)} \int_{\R^n} F(\bu, \be) d\be$ is also log-concave, i.e. $\ln f_{U^n}$ is concave function. 
Its Hessian is therefore negative semidefinite, i.e. $\nabla^2 \ln f_{U^n}(\bu) \preceq 0$. 
Then
\begin{equation}
    \nabla m(\bu) = -\beta\sigma^2 \nabla^2 \ln f_{U^n}(\bu) \succeq 0.
\end{equation}
This proves \cref{eq:postmean_jacobian_bounds}. 
Since the Jacobian $\nabla m(\bu)$ is a scalar multiple of the Hessian $\nabla^2 \ln f_{U^n}(\bu)$, it is symmetric. 
Then it has an orthogonal decomposition:
\begin{equation}
    \nabla m(\bu) = O\; \mathrm{diag}(\lambda_1, \cdots, \lambda_n)\; O^{\top},
\end{equation}
where \cref{eq:postmean_jacobian_bounds} implies $0 \le \lambda_i \le \frac{1}{\beta}$ for all $i$. 
For any $\bx \in \R^n$, 
\begin{align}
    \norm{ \nabla m(\bu) \bx}^2 = \sum^n_{i=1} \lambda^2_i \left( O^{\top} \bx \right)^2_i \le \frac{1}{\beta^2} \sum^n_{i = 1} \left( O^{\top} \bx \right)^2_i = \frac{1}{\beta^2} \norm{\bx}^2.
\end{align}
Fix arbitrary $\bu, \bv \in \R^n$, and define the connecting function $w(s) \triangleq \bv + s(\bu - \bv)$, where $0 \le s \le 1$. 
Then we have
\begin{equation}
    \frac{d}{ds} m(w(s)) = \nabla m(w(s)) (\bu - \bv).
\end{equation}
Integrating from $s = 0$ to $s = 1$,
\begin{equation}
    m(\bu) - m(\bv) = \int^1_0 \nabla m\left(\bv + s(\bu - \bv) \right) (\bu - \bv) ds.
\end{equation}
For the norm form, apply the triangle inequality,
\begin{align}
    \norm{m(\bu) - m(\bv)} &= \norm{ \int^1_0 \nabla m\left(\bv + s(\bu - \bv) \right) (\bu - \bv) ds } \\
    &\le \int^1_0 \norm{ \nabla m\left(\bv + s(\bu - \bv) \right) (\bu - \bv) } ds \\
    &\le \int^1_0 \frac{1}{\beta} \norm{ \bu - \bv } ds = \frac{1}{\beta} \norm{\bu - \bv}. 
\end{align}
This proves \cref{eq:pm_eucnorm_bound}. 
We already know $m(\mathbf 0) = \mathbf 0$. Then \cref{eq:pm_eucnorm_bound} further implies $\norm{m(\bu)} \le \frac{1}{\beta}\norm{\bu}$. 
To compare the inner products, we first derive
\begin{align}
    \ip{\bu}{ m(\bu)} - \ip{\bv}{m(\bv)} &= \ip{\bu}{ m(\bu)} - \ip{\bv}{m(\bu)} + \ip{\bv}{m(\bu)} - \ip{\bv}{m(\bv)} \\
    &= \ip{\bu - \bv}{m(\bu)} + \ip{\bv}{m(\bu) - m(\bv)}.
\end{align}
Thus,
\begin{align}
    \left|\ip{\bu}{m(\bu)} - \ip{\bv}{m(\bv)}\right| &\le \left| \ip{\bu - \bv}{m(\bu)} \right| + \left| \ip{\bv}{m(\bu) - m(\bv)} \right| \\
    &\le \norm{\bu - \bv} \norm{m(\bu)} + \norm{\bv} \norm{m(\bu) - m(\bv)} \\
    &\le \frac{1}{\beta}\norm{\bu - \bv} \norm{\bu} + \frac{1}{\beta} \norm{\bv}\norm{\bu - \bv} \\
    &= \frac{1}{\beta} \norm{\bu - \bv} \left( \norm{\bu} + \norm{\bv} \right).
\end{align}
This completes the proof. 
\end{proof}

\begin{definition}
For the constructed nested-lattice coding scheme in Section~\ref{subsec:code-construction} with fixed translation $t_n$, define
\begin{equation}
\begin{aligned}
    r_n(t_n) &\triangleq \frac{1}{n} H(L_{t_n} \mid K), & d_n(t_n) &\triangleq \frac{1}{n} \E[ \| X^n - L_{t_n} \|^2 ], \\
    k_n(t_n) &\triangleq \frac{1}{n}\KL(p_{t_n} \| v_{t_n} ), & b_n(t_n) &\triangleq \frac{1}{n} \E [ \| Z^n_{t_n} - L_{t_n} \|^2 ]. 
    \label{eq:eq:quantities-fix-t}
\end{aligned}
\end{equation}
\end{definition}
\begin{lemma}
\label{lem:average}
Fix the constraints $0 < R < \infty$ and $0 \le C < \infty$, and use the operational nested-lattice quantizers constructed directly at $(R, C)$. 
At every blocklength $n$, the following hold:
\begin{align}
    \E_{T_n}[r_n(T_n)] &\le R + \varepsilon_{R,n} \label{eq:rate-bound} \\
    c_n          &\le C + \varepsilon_{C,n} \\
    \E_{T_n}[d_n(T_n)] &= d_0(R) + \delta_{1,n}, \label{eq:avg-ope-distortion} \\
    \E_{T_n}[k_n(T_n)] &\le \varepsilon_{K,n}, \\
    \E_{T_n}[b_n(T_n)] &\le d_1(R, C) + \varepsilon_{B,n}.
\end{align}
For fixed $t_n$, the stochastic inverse sampled output $Z^n_{t_n}$ also satisfies:
\begin{align}
    \W^2(p_{Z^n_{t_n}}, g_{\sigma^2,n}) \le 2\sigma^2 \KL(p_{Z^n_{t_n}} \| g_{\sigma^2,n}) = 2n\sigma^2  k_n(t_n). 
    \label{eq:inverse-KL-W}
\end{align}
Here, for $i = 1, 2$, with $\varepsilon_{i,n}$, $\omega_{i,n}$ and $\Phi(x)$ defined in Definition~\ref{app-def:quantization-good-lattice-items}, 
we write $\delta_{i,n} \triangleq s_{i,n} - \tau_i$, and define the nonnegative error terms
\begin{align}
    \varepsilon_{R,n} \triangleq \frac{1}{2\ln2} \left( \left| \ln\frac{2\pi e \tau_1}{ V(\Lambda_1)^{2/n}} \right| + \frac{|\delta_{1,n}|}{q} \right), \quad \varepsilon_{C,n} \triangleq |c_n - C|, \quad \varepsilon_{K,n} \triangleq \frac{(\omega_{1,n} + \omega_{2,n})^2}{2\alpha^2\sigma^2}, \\
    \varepsilon_{B,n} \triangleq |\delta_{1,n}| + 2\sigma\sqrt{2\sigma^2 \varepsilon_{K,n}} + 2\sigma^2 \varepsilon_{K,n} + \frac{2(\omega_{1,n} + \omega_{2,n})}{\beta}\left( \sqrt{q + \delta_{1,n}} + \sqrt{q + \delta_{2,n}} \right).
\end{align}
Moreover, taking limits gives $\E_{T_n}[d_n(T_n)]\to d_0(R)$, $\E_{T_n}[r_n(T_n)] \to R$ and $\E_{T_n}[k_n(T_n)] \to 0$ as $n \to \infty$. 
\end{lemma}
\begin{proof} We apply the translation identities to each performance quantity.

\textbf{Average source-to-lattice distortion $d_n$.} 
Assume random translation $T_n$. By Lemma~\ref{lem:translation}, $L_{T_n} = \alpha X^n + E^n_1$ with independent $E^n_1$. 
Hence
\begin{align}
    \E_{T_n}[d_n(T_n)] &= \frac 1n \E [ \| X^n - L_{T_n} \|^2 ] \\
    &= (1 - \alpha)^2 \sigma^2 + s_{1,n} = d_0(R) + \delta_{1,n}.
\end{align}
This gives \cref{eq:avg-ope-distortion}. 

\textbf{Average operational rate $r_n$.} 
Expanding the Gaussian reference density gives
\begin{align}
    \KL(f_1 \| g_{q,n}) &= \int f_1(\bx) \ln \frac{f_1(\bx)}{g_{q,n}(\bx)} d\bx \\
    &= -h(f_1) \ln 2 + \frac{n}{2} \ln(2\pi q) + \frac{n(q + \delta_{1,n})}{2q}, 
\end{align}
Thus $n^{-1} h(f_1) = \frac{1}{2\ln2 } \ln(2\pi eq) + \frac{\delta_{1,n}}{2q \ln 2} - \frac{1}{n \ln 2}\KL(f_1 \| g_{q,n})$. 
The translation entropy identity in Lemma~\ref{lem:translation} and $R = \frac{1}{2} \log_2 (q / \tau_1)$ imply
\begin{align}
    \E_{T_n}[r_n(T_n)] &= \frac{1}{n} \int H(L_{t_n} \mid K) u_{2,n}(t_n) dt_n \\
    &= R + \frac{1}{2\ln2} \ln\frac{2\pi e\tau_1}{V(\Lambda_1)^{2/n}} + \frac{\delta_{1,n}}{2q\ln 2} - \frac{\KL(f_1 \| g_{q,n})}{n\ln2} \\
    &\le R + \frac{1}{2\ln 2}\left( \left| \ln\frac{2\pi e\tau_1}{V(\Lambda_1)^{2/n}} \right| + \frac{|\delta_{1,n}|}{q} \right) = R + \varepsilon_{R,n}.
\end{align}
This proves the rate bound in \cref{eq:rate-bound}. The quantization-good lattice convergence imply $\E_{T_n}[r_n(T_n)] \to R$ as $n\to\infty$. 

\textbf{Average divergence $k_n$.} Let $w \triangleq \theta_2 - \theta_1 \ge 0$. 
It is the variance difference between the two scaled Gaussian $\alpha X^n$, $\beta Y^n$. 
Let $G^n \sim \cN(0, wI_n)$ be independent. 
Then $f_2 = u_{2,n} * g_{w,n} * g_{\theta_1,n}$.
Since we also know $\tau_2 + w = \tau_1$, the same-common-noise coupling gives
\begin{align}
    \frac{1}{\sqrt{n}} \W(u_{2,n} * g_{w,n}, g_{\tau_1,n}) &= \frac{1}{\sqrt{n}}\W(u_{2,n} * g_{w,n}, g_{\tau_2 + w, n}) \\
    &\le \frac{1}{\sqrt{n}} \W(u_{2,n}, g_{\tau_2,n}) \\
    &\le \omega_{2,n}.
\end{align}
By the triangle inequality and common Gaussian smoothing inequality in \cref{eq:cg-smoothing},
\begin{align}
    \frac{1}{n} \KL(f_1 \| f_2) &= \frac 1n \KL( u_{1,n} * g_{\theta_1,n} \| u_{2,n} * g_{\theta_2,n} ) \\
    &= \frac 1n \KL( u_{1,n} * g_{\theta_1,n} \| u_{2,n} * g_{w,n} * g_{\theta_1,n} ) \\
    &\le \frac{1}{2n\theta_1} \W^2(u_{1,n}, u_{2,n} * g_{w,n}) \\ 
    &\le \frac{1}{2\theta_1} \left( \frac{1}{\sqrt{n}} \W(u_{1,n}, g_{\tau_1,n}) + \frac{1}{\sqrt{n}} \W( u_{2,n} * g_{w,n}, g_{\tau_1,n}) \right)^2 \\
    &\le \frac{1}{2\theta_1} \left( \frac{1}{\sqrt{n}} \W(u_{1,n}, g_{\tau_1,n}) + \frac{1}{\sqrt{n}} \W(g_{\tau_2,n}, u_{2,n}) \right)^2 \\
    &\le \frac{(\omega_{1,n} + \omega_{2,n})^2}{2\theta_1} \triangleq \varepsilon_{K,n}. 
\end{align}
This proves the claimed bound on $\E_{T_n}[k_n(T_n)]$. 

\textbf{Distribution of stochastic inverse sampled $Z^n_{t_n}$.} 
Consider virtual signal $Y^n = \by$ and let $\ell_{t_n}(\by) = Q_{\Lambda_2^{(n)} + t_n}(\beta \by)$. 
Consequently, with the sampling conditional density in \cref{eq:inverse-density}, the density of operational $Z^n_{t_n}$ can be written as
\begin{align}
    f_{Z^n_{t_n}}(\by) = \sum_{\ell \in \Lambda_2^{(n)} + t_n} p_{t_n}(\ell) f_{Z^n_{t_n} | L_{t_n}}(\by \mid \ell)
    = g_{\sigma^2,n}(\by) \mathbf 1\{\beta\by \in \ell_{t_n}(\by) + \cV_2\} \frac{p_{t_n}(\ell_{t_n}(\by))}{v_{t_n}(\ell_{t_n}(\by))}. 
\end{align}
Integrating over each source cell $\{\by: \beta\by \in \ell + \cV_2\}$ gives
\begin{align}
    \KL(f_{Z^n_{t_n}} \| g_{\sigma^2,n}) = \int f_{Z^n_{t_n}}(\by) \ln\frac{ f_{Z^n_{t_n}}(\by) }{g_{\sigma^2,n} (\by)} d\by 
    = \KL(p_{t_n} \| v_{t_n}) = n k_n(t_n). 
\end{align}
Talagrand's inequality further gives
\begin{equation}
    \frac 1n \W^2( f_{Z^n_{t_n}}, g_{\sigma^2,n} ) \le \frac 1n 2\sigma^2 \KL( f_{Z^n_{t_n}} \| g_{\sigma^2, n} ) = 2\sigma^2 k_n(t_n). 
\end{equation}
This proves the second assertion in \cref{eq:inverse-KL-W}. 

\textbf{Average lattice-to-sampler distortion $b_n$.} 
Let $f_{Z^n_{T_n}} \triangleq \E_{t_n \sim u_{2,n}}[f_{Z^n_{t_n}}]$ denote the density after averaging $t_n$. 
The convexity of relative entropy in its first argument gives
\begin{align}
    \KL(f_{Z^n_{T_n}} \| g_{\sigma^2,n}) &= \KL(\E_{t_n \sim u_{2,n}}[f_{Z^n_{t_n}}] \| g_{\sigma^2,n}) \\
    &\le \E_{t_n \sim u_{2,n}}[ \KL(f_{Z^n_{t_n}} \| g_{\sigma^2,n})] \\
    &= \E_{t_n \sim u_{2,n}}[ \KL(p_{t_n} \| v_{t_n}) ] \\
    &= \E_{t_n \sim u_{2,n}}[n k_n(t_n)] \le n\varepsilon_{K,n}. 
\end{align}
Therefore
\begin{align}
    \frac{1}{\sqrt{n}}\W(f_{Z^n_{T_n}}, g_{\sigma^2,n}) &\le \frac{1}{\sqrt{n}} \sqrt{ 2\sigma^2 \KL(f_{Z^n_{T_n}} \| g_{\sigma^2,n}) } \\
    &\le \frac{1}{\sqrt{n}} \sqrt{2\sigma^2 n \varepsilon_{K,n}} = \sqrt{2\sigma^2 \varepsilon_{K,n}}. 
\end{align}
For any coupling of $Z^n_T$ and $G^n \sim \cN(0, \sigma^2 I_n)$, the reverse triangle inequality gives
\begin{equation}
    \left| \sqrt{\frac{1}{n} \E[\| Z^n_{T_n} \|^2]} - \sigma \right| = \left| \sqrt{\frac{1}{n} \E[\| Z^n_{T_n} \|^2]} - \sqrt{\frac{1}{n} \E[\| G^n \|^2]} \right| \le \sqrt{\frac{1}{n} \E[\| Z^n_{T_n} - G^n \|^2] }.
\end{equation}
The LHS depends only on $f_{Z^n_{T_n}}$. Thus taking the optimal Wasserstein-$2$ coupling on the RHS gives
\begin{equation}
    \left| \sqrt{\frac{1}{n} \E[\norm{Z^n_{T_n}}^2]} - \sigma \right| \le \sqrt{\frac 1n \W^2(f_{Z^n_{T_n}}, g_{\sigma^2,n}) } \le \sqrt{2\sigma^2 \varepsilon_{K,n}}. 
\end{equation}
Then
\begin{align}
    \left| \frac{1}{n}\E[\| Z^n_{T_n} \|^2] - \sigma^2 \right| &= \left| \left( \sqrt{\frac{1}{n} \E[\|Z^n_{T_n}\|^2]} - \sigma \right) \left( \sqrt{\frac{1}{n} \E[\|Z^n_{T_n}\|^2]} + \sigma \right) \right| \\
    &\le \left| \sqrt{\frac{1}{n} \E[\| Z^n_{T_n} \|^2]} - \sigma \right| \left| \sqrt{\frac{1}{n} \E[\| Z^n_{T_n} \|^2]} + \sigma \right| \\
    &= \left| \sqrt{\frac{1}{n} \E[\| Z^n_{T_n} \|^2]} - \sigma \right|  \left| \sqrt{\frac{1}{n} \E[\| Z^n_{T_n} \|^2]} - \sigma + 2\sigma \right| \\
    &\le \left| \sqrt{\frac{1}{n} \E[\| Z^n_{T_n} \|^2]} - \sigma \right|  \left( \left| \sqrt{\frac{1}{n} \E[\| Z^n_{T_n} \|^2]} - \sigma \right| + 2\sigma \right) \\
    &\le \sqrt{2\sigma^2 \varepsilon_{K,n}} \left( 2\sigma + \sqrt{2\sigma^2 \varepsilon_{K,n}} \right) \\
    &\le 2\sigma\sqrt{2\sigma^2\varepsilon_{K,n}} + 2\sigma^2 \varepsilon_{K,n}.
\end{align}
This bound alone does not directly determine the coupling cost $b_n(t_n)$, because it does not determine the cross moment. 
To obtain the transport bound, couple $E^n_i$ and $G^n_i \sim \cN(0, \tau_i I_n)$ optimally. 
Add the same independent Gaussian vector of variance $\theta_i$ to both $E^n_i$ and $G^n_i$.
The squared difference is unchanged, while the resulting marginals are $f_i$ and $g_{q,n}$. Therefore
\begin{align}
    \frac{1}{\sqrt{n}} \W(f_1, f_2) &\le \frac{1}{\sqrt{n}} \W(f_1, g_{q,n}) + \frac{1}{\sqrt{n}} \W(f_2, g_{q,n}) \\
    &= \frac{1}{\sqrt{n}} \W(u_{1,n} * g_{\theta_1,n}, g_{\tau_1 + \theta_1, n}) + \frac{1}{\sqrt{n}} \W(u_{2,n} * g_{\theta_2,n}, g_{\tau_2 + \theta_2, n}) \\
    &\le \frac{1}{\sqrt{n}} \W(u_{1,n}, g_{\tau_1, n}) + \frac{1}{\sqrt{n}} \W(u_{2,n}, g_{\tau_2,n}) \\
    & \le \omega_{1,n} + \omega_{2,n}. 
\end{align}
Now following the setting in Lemma~\ref{lem:posterior}, consider the virtual additive channel $U^n = \beta Y^n + E^n_2$, where $Y^n \sim g_{\sigma^2,n}$, $E^n_2 \sim u_{2,n}$, and $Y^n \indep E^n_2$. 
Apparently $f_{U^n} = f_2$. Define
\begin{align}
    m(\bu) \triangleq \E[Y^n \mid U^n = \bu], \qquad r(\bu) \triangleq \E[E^n_2 \mid U^n = \bu]. 
\end{align}
Notice that the conditional expectation gives the exact cross moment
\begin{align}
    \int \ip{\bu}{m(\bu) } f_2(\bu) d\bu &= \E [\ip{U^n}{\E[Y^n | U^n]} ] \\
    &= \E [ \ip{\beta Y^n + E^n_2}{Y^n} ] \\
    &= n \beta \sigma^2. 
\end{align}
Let $(A^n, B^n)$ follows the optimal Wasserstein-2 coupling $P^*_{A^n B^n} \in \Pi( f_1, f_2)$. 
Then we have
\begin{align}
    \frac{1}{n} \left| \int \ip{\bu}{m(\bu)} ( f_1(\bu) - f_2(\bu) ) d\bu \right| &= \frac{1}{n} \left| \E[\ip{A^n}{m(A^n)}] - \E[\ip{B^n}{m(B^n)}] \right| \\
    &= \frac{1}{n} \left| \E[ \ip{A^n}{m(A^n)} - \ip{B^n}{m(B^n)} ] \right| \\
    &\le \frac{1}{n} \E[ \left| \ip{A^n}{m(A^n)} - \ip{B^n}{m(B^n)} \right|] \\
    &\le \frac{1}{n\beta} \E[ \| A^n - B^n \| \left( \| A^n \| + \| B^n \| \right) ] \\
    &\le \frac{1}{n\beta} \sqrt{ \E[ \| A^n - B^n \|^2]} \sqrt{ \E[(\| A^n \| + \| B^n \| )^2]} \\
    &\le \frac{1}{n\beta} \W(f_1, f_2) \left( \sqrt{ \E[\| A^n \|^2]} + \sqrt{\E[\| B^n \|^2]} \right) \\
    &\le \frac{\omega_{1,n} + \omega_{2,n}}{\beta} \left( \sqrt{q + \delta_{1,n}} + \sqrt{q + \delta_{2,n}} \right).
\end{align}
Finally, we know $\E[Z^n_{t_n} \mid L_{t_n} = \ell] = m(\ell)$ for every fixed $t_n$, and the average density of $f_{L_{T_n}} = f_1$. 
Subtract $d_1(R, C) = \sigma^2 + q - 2\beta\sigma^2$, and we have
\begin{align}
    \E_{T_n}[b_n(T_n)] - d_1(R, C) &= \frac{1}{n}\E[\| Z^n_{T_n} - L_{T_n} \|^2] - d_1(R,C) \\
    &= \frac 1n \E[\| Z^n_{T_n} \|^2] + \frac 1n \E[\| L_{T_n} \|^2] - \frac 2n\E[ L_{T_n} Z^n_{T_n}] - (\sigma^2 + q - 2\beta \sigma^2) \\
    &= \left( \frac{1}{n} \E[\| Z^n_{T_n} \|^2] - \sigma^2 \right) + \left( \frac{1}{n}\E[\|L_{T_n}\|^2] - q \right) - \frac{2}{n}\int \ip{\bu}{m(\bu)} ( f_1(\bu) - f_2(\bu) ) d\bu
\end{align}
Take the absolute value, the resulting upper bound on the absolute difference is exactly $\varepsilon_{B,n}$. 

\textbf{Limits of all error terms.} The quantization-good nested-lattice properties give
\begin{align}
    \lim_{n\to\infty} \delta_{i,n} = 0, \qquad \lim_{n\to\infty} \varepsilon_{i,n} = 0, \qquad \lim_{n\to\infty} \omega_{i,n} = 0, \qquad \lim_{n\to\infty} \frac{V(\Lambda_i^{(n)})^{2/n}}{2\pi e\tau_i} = 1, \quad i = 1,2.
\end{align}
Since $\alpha, \beta$ are fixed and strictly positive parameters, every error term tends to zero. 
This completes the proof. 
\end{proof}


\begin{lemma}[Finite-block converse]\label{prop:converse}
Consider any length-$n$ code in the model of Section~\ref{sec:sys-model-and-limits}, with rate at most $R$, common-randomness rate at most $C$, and perception constraint $P$. Then
\begin{equation}
    \frac{1}{n}\E [\| X^n - \hat{X}^n \|^2 ] \ge d_0(R) + \left[ \left( \sqrt{d_1(R, C)} - \sqrt{P}\right)_+ \right]^2.
\end{equation}
\end{lemma}
\begin{proof}
Let $S \triangleq (J, K)$, $\tilde X^n \triangleq \E[X^n \mid S]$, and define
\begin{align}
    d \triangleq \frac{1}{n}\E [\| X^n - \tilde X^n \|^2 ], \qquad \tilde q \triangleq \frac{1}{n}\E [\| \tilde X^n \|^2 ]. 
\end{align}
Apparently $\tilde q = \sigma^2 - d$. 
Independence of $K$ and $X^n$ and the Gaussian entropy bound give
\begin{align}
    nR &\ge \E[l_K(J)] \ge H(J \mid K) \\ 
    &\ge I(X^n; J \mid K) = I(X^n; S) \\
    &= h(X^n) - h(X^n| S) \\
    &= h(X^n) - h(X^n - \tilde X^n | S) \\
    &\ge \frac{n}{2} \log_2 \frac{\sigma^2}{d}.
    \label{eq:ope-gauss-entropy-bound}
\end{align}
Hence, 
\begin{equation}
    d \ge \sigma^2 2^{-2R} = d_0(R), \qquad 0 \le \tilde q \le q = \sigma^2(1 - 2^{-2R} ). \label{eq:converse-param-bounds}
\end{equation}
Next, consider any coupling of $(\tilde X^n, Y^n) \sim P_{\tilde X^n Y^n}$ where $Y^n \sim \cN(0, \sigma^2I_n)$. 
The coupling need not equal the source-conditional-mean distribution $P_{X^n \tilde X^n}$. 
If $\tilde q > 0$, define $\tilde s \triangleq \E [ Y^n \tilde X^n ] / n$.
Consider the linear estimate $(\tilde s / \tilde q) \tilde X^n$, the induced distortion per dimension is
\begin{equation}
    \frac{1}{n} \E [ \| Y^n - (\tilde s / \tilde q) \tilde X^n \|^2 ] = \sigma^2 - \frac{\tilde s^2}{\tilde q}. 
\end{equation}
Since $\tilde X^n = \E[X^n \mid S]$ is a deterministic function of countable variable $S$, we have
\begin{align}
    n(R + C) &\ge nR + \log_2 |\cK| \ge H(J \mid K) + H(K) \\
    &= H(S) \ge H(\tilde X^n) \ge I(Y^n; \tilde X^n) \\
    &= h(Y^n) - h(Y^n | \tilde X^n) \\
    &= h(Y^n) - h (Y^n - (\tilde s / \tilde q) \tilde X^n | \tilde X^n ) \\
    &\ge h(Y^n) - h (Y^n - (\tilde s / \tilde q) \tilde X^n ) \\
    &\ge \frac{n}{2} \log_2 \frac{\sigma^2}{\sigma^2 - \tilde s^2 / \tilde q},
\end{align}
which yields
\begin{equation}
    \tilde s^2 \le \sigma^2 \tilde q (1 - 2^{-2(R+C)}). 
\end{equation}
Therefore such coupling satisfies
\begin{align}
    \frac{1}{n} \E[ \| Y^n - \tilde X^n \|^2 ] &= \frac 1n \E[\|Y^n\|^2] + \frac 1n \E[\|\tilde X^n \|^2] - \frac 2n \E[Y^n\tilde X^n] \\
    &= \sigma^2 + \tilde q - 2\tilde s \\
    &\ge \sigma^2 + \tilde q - 2\sigma \sqrt{ \tilde q(1 - 2^{-2(R+C)})} \triangleq F(\tilde q). \label{eq:converse-v-cost-bound}
\end{align}
For $R = 0$, \cref{eq:converse-param-bounds} forces $\tilde q = 0$. Then $\tilde X^n = 0$ almost surely.
The same bound in \cref{eq:converse-v-cost-bound} holds with
\begin{equation}
    \frac 1n \E[\| Y^n - \tilde X^n \|^2] \ge F(0) = d_1(0, C) = \sigma^2.
\end{equation}
For $R > 0$ and $0 < \tilde q \le q$, since $2^{-2(R+C)} \le 2^{-2R}$, 
\begin{equation}
    F'(\tilde q) = 1 - \sqrt{\frac{\sigma^2 (1 - 2^{-2(R+C)})}{\tilde q}} \le 1 - \sqrt{\frac{1 - 2^{-2(R+C)}}{1 - 2^{-2R}}} \le 0.
\end{equation}
Thus $F$ is nonincreasing on $(0,q]$, and continuity extends this monotonicity to $[0,q]$. At $R=0$, $q=0$ and $F(q)=\sigma^2$ directly.
Therefore,
\begin{equation}
    \frac 1n \E[\| Y^n - \tilde X^n \|^2] \ge F(\tilde q) \ge F(q) = d_1(R, C). 
\end{equation}
Notice that the bound holds for arbitrary coupling of $(\tilde X^n, Y^n)$. 
Then applying the optimal Wasserstein-$2$ coupling, we have:
\begin{equation}
    \frac{1}{n}\W^2(p_{\tilde X^n}, g_{\sigma^2,n}) \ge d_1(R, C). 
    \label{eq:mmse-source-w2-lower-bound}
\end{equation}
By the Markov chain $X^n - (J,K) - \hat X^n$, we now have the distortion:
\begin{align}
    \frac{1}{n} \E [ \| X^n - \hat{X}^n \|^2 ] &= \frac{1}{n} \E[ \| X^n - \tilde{X}^n \|^2 ] + \frac{1}{n} \E[ \| \tilde X^n - \hat{X}^n \|^2 ] \\
    &\ge d_0(R) + \frac{1}{n} \W^2( p_{\tilde X^n}, p_{\hat X^n} ) \\
    &\ge d_0(R) + \left[\left( \frac{1}{\sqrt{n}}\W(p_{\tilde X^n}, p_{X^n}) - \frac{ 1 }{\sqrt{n}} \W(p_{\hat{X}^n}, p_{X^n}) \right)_+ \right]^2 \\
    &\ge d_0(R) + \left[ \left( \sqrt{d_1(R, C) } - \sqrt{P} \right)_+ \right]^2.
\end{align}
This proves the converse. 
\end{proof}


\subsection{Deterministic Translation Analysis}
\begin{lemma}[Deterministic translation]\label{lem:high-prob-good-translation}
Fix $0 < R < \infty$ and $0 \le C < \infty$, and use the nested lattice sequence and gains constructed above.
At each $n$, let $T_n \sim u_{2,n}$ be independent of the source and all operational randomness.
There exist measurable sets $\cA_n \subseteq \cV^{(n)}_2$ such that, for every $\epsilon > 0$ and all sufficiently large $n$,
\begin{equation}
    \Pr\left\{ T_n \in \cA_n \right\} \ge 1 - \epsilon,
\end{equation}
and every $t_n \in \cA_n$ satisfies
\begin{equation}
\begin{aligned}
    |r_n(t_n)-R| & \le \epsilon, & k_n(t_n) &\le \epsilon,\\
    |d_n(t_n) - d_0(R)| &\le \epsilon, & |b_n(t_n) - d_1(R, C)| &\le \epsilon.
\end{aligned}
\end{equation}
\end{lemma}
\begin{proof}
Apply the construction in Section~\ref{sec:construction} with rate constraints $(R, C)$. 
The quantization-good nested lattice pair satisfies \cref{eq:quantization-goodness}. 
Use the four quantities defined in \cref{eq:eq:quantities-fix-t}. 
\paragraph{Step 1. Nonnegative rate-distortion gap} For any fixed translation $T_n = t_n$, the independence of $K$ and $X^n$, and the Gaussian entropy bound imply
\begin{align}
    n \; r_n(t_n) &= H(L_{t_n} \mid K) \\
    &\ge I(X^n; L_{t_n} \mid K) = I(X^n; L_{t_n}, K) \\
    &= h(X^n) - h(X^n \mid L_{t_n}, K) \\
    &\ge \frac{n}{2} \log_2 (2\pi e \sigma^2) - h(X^n - L_{t_n}) \\ \label{eq:gaussian-rate-bound}
    &\ge \frac{n}{2} \log_2 \frac{\sigma^2}{d_n(t_n)}.
\end{align}
To make one simultaneous selection, we first define the following quantity:
\begin{equation}
    \Delta_n(t_n) \triangleq (r_n(t_n) - R) \ln 2 + \frac{d_n(t_n) - d_0(R)}{2d_0(R)} + k_n(t_n). 
    \label{eq:supporting-gap}
\end{equation}
Since $R = \frac{1}{2} \log_2 (\sigma^2 / d_0(R))$, it also can be shown that $\Delta_n(t_n)$ satisfies
\begin{align}
    \Delta_n(t_n) &\ge \frac 12 \ln \frac{\sigma^2}{d_n(t_n)} - \frac{1}{2}\ln\frac{\sigma^2}{d_0(R)} + \frac{d_n(t_n) - d_0(R)}{2d_0(R)} + k_n(t_n) = \frac 12 \Phi\!\left( \frac{d_n(t_n)}{d_0(R)} \right) + k_n(t_n) \ge 0. 
    \label{eq:gap-lower}
\end{align}
The last inequality comes from $\Phi(x) = x - 1 - \ln x \ge 0$ for $x > 0$ and nonnegativity of relative entropy $k_n(t_n) \ge 0$. 
Lemma~\ref{lem:average} gives:
\begin{align}
    \E[\Delta_n(T)] &= (\E[ (r_n(T_n)] - R) \ln 2 + \frac{\delta_{1,n}}{2d_0(R)} + \E[k_n(T_n)] \\
    &\le \varepsilon_{R,n} \ln 2 + \varepsilon_{K,n} + \frac{|\delta_{1,n}|}{2d_0(R)} \triangleq \kappa_n
    \label{eq:translation-gap-mean-bound}
\end{align}

\paragraph{Step 2. Rate, distortion, and divergence bounds} Set $\epsilon_n \triangleq \sqrt{\kappa_n}+1/n$ and define the good set $\cA^0_n \triangleq \{t \in \cV_2: \Delta_n(t_n) \le \epsilon_n\}$ for translation $t$. 
Markov's inequality and \cref{eq:translation-gap-mean-bound} imply
\begin{equation}
    \Pr\{ T_n \notin \cA^0_n \} = \Pr\{ \Delta_n(T_n) > \epsilon_n \} \le \frac{\E[\Delta_n(T_n)]}{\epsilon_n} \le \frac{\kappa_n}{\epsilon_n}
    \label{eq:translation-failure-prob}
\end{equation}
For $t_n \in \cA^0_n$, \cref{eq:gap-lower} also gives
\begin{equation}
    k_n(t_n) \le \epsilon_n, \qquad t_n \in \cA^0_n.
    \label{eq:translation-kl-bound}
\end{equation}
and $\Phi(d_n(t_n) / d_0(R)) \le 2\epsilon_n$. 
Now consider $\Phi(z)$ with $z = d_n(t_n)/d_0(R)$. First, if $z \ge 1$, observe that
\begin{equation}
    \Phi(z) = \int^z_1 \frac{u - 1}{u} du \ge \frac{1}{z} \int^z_1 (u-1) du = \frac{(z - 1)^2}{2z}.
\end{equation}
Then we have $(z - 1)^2 \le 4z\epsilon_n$. Write $x \triangleq z - 1$, the inequality becomes $x^2 - 4\epsilon_nx  - 4\epsilon_n \le 0$. Then we have 
\begin{equation}
    z - 1 \le 2\epsilon_n + 2\sqrt{\epsilon^2_n + \epsilon_n}.
\end{equation}
If $0 < z \le 1$, observe that
\begin{equation}
    \Phi(z) = \int^1_z \frac{1 - u}{u} du \ge \int^1_z (1 - u) du = \frac{(1 - z)^2}{2}.
\end{equation}
Then we have $(1 - z)^2 \le 4\epsilon_n$, and hence $1 - z \le 2\sqrt{\epsilon_n}$. The two cases prove
\begin{equation}
    \left| \frac{d_n(t_n)}{d_0(R)} - 1 \right| = \frac{ |d_n(t_n) - d_0(R)| }{d_0(R)} \le 2\epsilon_n + 2\sqrt{\epsilon^2_n + \epsilon_n} \triangleq \epsilon^{\prime}_n, \qquad t_n \in \cA^0_n.
    \label{eq:translation-distortion-bound}
\end{equation}
For $r_n(t)$ with $t \in \cA^0_n$, following \cref{eq:gap-lower}, we have
\begin{equation}
    0 \le (r_n(t) - R) \ln 2 + \frac{d_n(t_n) - d_0(R)}{2d_0(R)} \le \epsilon_n.
\end{equation}
Rearranging and using \cref{eq:translation-distortion-bound} yields
\begin{equation}
    -\frac{\epsilon^{\prime}_n}{2\ln2} \le r_n(t_n) - R \le \frac{\epsilon_n + \epsilon^{\prime}_n/2}{\ln 2}.
\end{equation}
Therefore,
\begin{equation}
    |r_n(t_n) - R| \le \frac{\epsilon_n + \epsilon^{\prime}_n/2}{\ln 2} \triangleq \epsilon^{\prime\prime}_n, \qquad t_n \in \cA^0_n. 
    \label{eq:translation-rate-bound}
\end{equation}
Thus all three bounds in \cref{eq:translation-kl-bound,eq:translation-distortion-bound,eq:translation-rate-bound} hold on the same good set $\cA^0_n$. 

\paragraph{Step 3. Lower bound on inverse-generator coupling cost} For fixed $t$, define $\tilde X^n_{t_n} \triangleq \E[X^n \mid L_{t_n}, K]$. Then the distortion $d_n(t_n)$ can be written as:
\begin{align}
    d_n(t_n) &= \frac 1n \E[ \| X^n - L_{t_n} \|^2 ] \\
    &= \frac1n \E[\| X^n - \tilde X^n_{t_n} \|^2 ] + \frac 1n \E[\| \tilde X^n_{t_n} - L_{t_n} \|^2 ] \label{eq:MMSE-orthogonal-decomposition} \\
    &\ge \frac 1n \E[\| X^n - \tilde X^n_{t_n} \|^2 ]. \label{eq:MMSE-orthogonality}
\end{align}
For $t_n \in \cA^0_n$, by the distortion bound in \cref{eq:translation-distortion-bound}, we have $d_n(t_n) \le (\epsilon^{\prime}_n + 1)d_0(R)$. This implies
\begin{equation}
    \frac 1n \E[\| X^n - \tilde X^n_{t_n} \|^2] \le (\epsilon^{\prime}_n + 1)d_0(R).
    \label{eq:mmse-estimation-upper-bound}
\end{equation} 
Applying the entropy bound in \eqref{eq:gaussian-rate-bound} to $\tilde X^n_{t_n}$ instead of $L_t$ gives $\frac{1}{n} \E[\| X^n - \tilde X^n_{t_n} \|^2] \ge \sigma^2 2^{-2r_n(t_n)}$.
For $t_n \in \cA^0_n$, \cref{eq:translation-rate-bound} gives $r_n(t_n) \le R + \epsilon^{\prime\prime}_n$. Therefore,
\begin{equation}
    \frac{1}{n} \E[\| X^n - \tilde X^n_{t_n} \|^2] \ge \sigma^2 2^{-2r_n({t_n})} \ge \sigma^2 2^{-2 (R + \epsilon^{\prime\prime}_n)} = d_0(R) 2^{-2\epsilon^{\prime\prime}_n}.
    \label{eq:mmse-estimation-lower-bound}
\end{equation}
Combining \cref{eq:mmse-estimation-lower-bound,eq:mmse-estimation-upper-bound} gives
\begin{equation}
    d_0(R) 2^{-2\epsilon^{\prime\prime}_n} \le \frac 1n \E[\| X^n - \tilde X^n_{t_n} \|^2] \le (\epsilon^{\prime}_n + 1)d_0(R), \qquad t_n \in \cA^0_n.
\end{equation}
Thus,
\begin{equation}
    \left| \frac 1n \E[\| X^n - \tilde X^n_{t_n} \|^2] - d_0(R) \right| \le d_0(R) ( \epsilon^{\prime}_n + 1 - 2^{-2\epsilon^{\prime\prime}_n} ) \triangleq \epsilon^{\prime\prime\prime}_n.
    \label{eq:mmse-estimation-to-d0}
\end{equation}
In addition, for $\E[\|\tilde X^n_{t_n} - L_{t_n}\|^2]/n$ in \cref{eq:MMSE-orthogonal-decomposition}, we have
\begin{align}
    \frac 1n \E[\|\tilde X^n_{t_n} - L_{t_n} \|^2 ] &= d_n(t_n) - \frac 1n \E[\|X^n - \tilde X^n_{t_n}\|^2] \\
    &\le  d_0(R) ( \epsilon^{\prime}_n + 1 - 2^{-2\epsilon^{\prime\prime}_n} ) = \epsilon^{\prime\prime\prime}_n. 
    \label{eq:mmse-estimation-lattice-vanish}
\end{align}

The Wasserstein bound in \cref{eq:mmse-source-w2-lower-bound} depends on the communication-rate and common-randomness-rate constraints $(R, C)$. 
On $\cA^0_n$, we have the rate budgets:
\begin{equation}
    r_n(t_n) \le R + \epsilon^{\prime\prime}_n, \quad c_n \le C + \varepsilon_{C,n}.
\end{equation}
Applying the rate budget form of Lemma~\ref{prop:converse}, we have
\begin{equation}
    \frac 1n \W^2(p_{\tilde X^n_{t_n}}, g_{\sigma^2,n}) \ge d_1(R + \epsilon^{\prime\prime}_n, C + \varepsilon_{C,n}).
    \label{eq:mmse-source-w2-lower-bound-n}
\end{equation}
On the other hand, the Wasserstein bound of $Z^n_t$ in \cref{eq:inverse-KL-W} gives
\begin{align}
    \sqrt{d_1(R + \epsilon^{\prime\prime}_n, C + \varepsilon_{C,n})} &\le \frac{1}{\sqrt{n}} \W(p_{\tilde X^n_{t_n}}, g_{\sigma^2, n}) \\
    &\le \frac{1}{\sqrt{n}} \W( p_{\tilde X^n_{t_n}}, p_{L_t} ) + \frac{1}{\sqrt{n}} \W(p_{L_{t_n}}, p_{Z^n_{t_n}}) + \frac{1}{\sqrt{n}} \W(p_{Z^n_{t_n}}, g_{\sigma^2, n}) \\
    &\le \sqrt{ \frac 1n \E[\|\tilde X^n_{t_n} - L_{t_n} \|^2]} + \sqrt{ \frac 1n \E[\|L_{t_n} - Z^n_{t_n} \|^2 ]} + \sqrt{2\sigma^2 k_n(t_n)} \\
    &\le \sqrt{ \epsilon^{\prime\prime\prime}_n } + \sqrt{b_n(t_n)} + \sqrt{2\sigma^2 \epsilon_n}. 
\end{align}
Rearranging above gives 
\begin{equation}
    b_n(t) \ge \left( \sqrt{d_1(R + \epsilon^{\prime\prime}_n, C + \varepsilon_{C,n})} - \sqrt{\epsilon^{\prime\prime\prime}_n } - \sqrt{2\sigma^2 \epsilon_n} \right)^2_+ \triangleq \underline{b}_n, \qquad t_n \in \cA^0_n. 
    \label{eq:translation-b-lower-bound}
\end{equation}

\paragraph{Step 4. A quantitative bound for coupling cost} On good set $\cA^0_n$, \cref{eq:translation-b-lower-bound} gives
\begin{equation}
    [d_1(R, C) - b_n(t)]_+ \le [d_1(R, C) - \underline{b}_n]_+, \qquad t_n \in \cA^0_n.
\end{equation}
In addition, nonnegativity of $b_n(t)$ always gives $[d_1(R, C) - b_n(t)]_+ \le d_1(R, C)$. 
Apply \cref{eq:translation-failure-prob} gives
\begin{align}
    \E_{T_n}[ [d_1(R, C) - b_n(T_n)]_+] &= \E_{T_n}[ [d_1(R, C) - b_n(T_n)]_+ \ind\{T_n \in \cA^0_n\}] + \E_{T_n}[ [d_1(R, C) - b_n(T_n)]_+ \ind\{T_n \notin \cA^0_n\} ] \\
    &\le [d_1(R, C) - \underline{b}_n]_+ + d_1(R, C) \Pr\{ T_n \notin \cA^0_n \} \\
    &\le [d_1(R, C) - \underline{b}_n]_+ + d_1(R, C) \kappa_n / \epsilon_n. 
\end{align}
For every real $x$, $|x| = x + 2[-x]_+$. Applying this to $x = b_n(T_n) - d_1(R, C)$ yields
\begin{align}
    \E_{T_n}[| b_n(T_n) - d_1(R, C) | ] &= \E_{T_n}[b_n(T_n)] - d_1(R, C) + 2 \E_{T_n}[ [d_1(R, C) - b_n(T_n)]_+ ] \\
    &\le \varepsilon_{B,n} + 2([d_1(R, C) - \underline{b}_n]_+ + d_1(R, C) \kappa_n /\epsilon_n ) \\
    &\triangleq \eta_{n}.
    \label{eq:translation-b-L1-bound}
\end{align}
This provides a bound for the absolute coupling cost. 

\paragraph{Step 5. The final good set} All error terms in Lemma~\ref{lem:average} tend to zero. Hence $\kappa_n\to0$, and our choice $\epsilon_n=\sqrt{\kappa_n}+1/n$ gives
\begin{equation}
    \epsilon_n\to0,\qquad \frac{\kappa_n}{\epsilon_n}\le\sqrt{\kappa_n}\to0.
\end{equation}
It follows from their definitions that $\epsilon_n^{\prime},\epsilon_n^{\prime\prime},\epsilon_n^{\prime\prime\prime}\to0$.
Continuity of $d_1$ at the fixed pair $(R,C)$ and \cref{eq:translation-b-lower-bound} imply $\underline b_n\to d_1(R,C)$.
Thus \cref{eq:translation-b-L1-bound} gives $\eta_n\to0$.
We can now choose a second tolerance $\epsilon_n^{(4)}\triangleq\sqrt{\eta_n}+1/n$ and define
\begin{equation}
    \cA_n \triangleq \cA^0_n \cap \cA^1_n, \quad \cA^1_n \triangleq \{ t_n \in \cV_2 : |b_n(t_n) - d_1(R, C)| \le \epsilon_n^{(4)} \}.
    \label{eq:definition-final-good-set}
\end{equation}
Again, by Markov's inequality and \cref{eq:translation-b-L1-bound},
\begin{equation}
    \Pr\{ T_n \notin \cA^1_n \} = \Pr\{ |b_n(T_n) - d_1(R, C)| > \epsilon_n^{(4)} \} \le \frac{\E_{T_n}[|b_n(T_n) - d_1(R, C)|]}{\epsilon_n^{(4)}} \le\frac{\eta_{n}}{\epsilon_n^{(4)}}.
\end{equation}
The union bound and \cref{eq:translation-failure-prob} imply
\begin{align}
    \Pr\{ T_n \notin \cA_n \} &= \Pr\{ T_n \notin \cA^0_n \cap \cA^1_n \} \\
    &\le \Pr\{ T_n \notin \cA^0_n \} + \Pr\{ T_n \notin \cA^1_n \} \\
    &\le \frac{\kappa_n}{\epsilon_n} + \frac{\eta_{n}}{\epsilon_n^{(4)}}.
\end{align}
Collect the failure-probability bound and the four performance bounds in one tolerance:
\begin{equation}
    \epsilon_n^{(5)}\triangleq\max\left\{
        \frac{\kappa_n}{\epsilon_n}+\frac{\eta_n}{\epsilon_n^{(4)}},\;
        \epsilon_n^{\prime\prime},\;\epsilon_n,\;
        d_0(R)\epsilon_n^{\prime},\;\epsilon_n^{(4)}\right\}\longrightarrow0.
    \label{eq:translation-unified-error}
\end{equation}
Here the first entry vanishes because $\kappa_n/\epsilon_n\le\sqrt{\kappa_n}$ and $\eta_n/\epsilon_n^{(4)}\le\sqrt{\eta_n}$.
Given any $\epsilon>0$, choose $N_\epsilon$ so that $\epsilon_n^{(5)}\le\epsilon$ for every $n\ge N_\epsilon$.
For these blocklengths, the same set $\cA_n$ satisfies
\begin{equation}
    \Pr\{T_n\in\cA_n\}\ge1-\epsilon,
\end{equation}
and every $t_n\in\cA_n$ satisfies all four bounds in the statement.
Since this holds for every $\epsilon>0$, we further obtain
\begin{equation}
    0\le\limsup_{n\to\infty}\Pr\{T_n\notin\cA_n\}\le\epsilon
    \quad\text{for every }\epsilon>0,
\end{equation}
and hence $\lim_{n\to\infty}\Pr\{T_n\notin\cA_n\}=0$.
This completes the proof.
\end{proof}

\subsection{Proof of Theorem~\ref{thm:main}}
Now we provide the proof for Theorem~\ref{thm:main} based on the results established above. 
\begin{proof} We first prove the achievability based on the results proved in Lemma~\ref{lem:high-prob-good-translation}. Then we provide a converse proof based on Lemma~\ref{prop:converse}.

\paragraph{Step 1. Achievability} Apply the construction above at the prescribed rate constraints $(R, C)$, with $d_0 \triangleq d_0(R)$ and $d_1 = d_1(R, C)$. 
Lemma~\ref{lem:high-prob-good-translation} gives measurable good set $\cA_n \subseteq \cV_3$. 
For all sufficiently large $n$, choose a deterministic $t_n \in \cA_n$. The same translation satisfies
\begin{equation}
\begin{aligned}
    |d_n(t_n) - d_0| &\le d_0 \epsilon^{\prime}_n, & |r_n(t_n) - R| &\le \epsilon^{\prime\prime}_n \\
    k_n(t_n) &\le \epsilon_n, & |b_n(t_n) - d_1| &\le \epsilon^{(4)}_n,
\end{aligned}
\end{equation}
where $\epsilon_n, \epsilon^{\prime}_n, \epsilon^{\prime\prime}_n, \epsilon^{\prime\prime\prime}_n, \epsilon^{(4)}_n $ are all nonnegative and tend to zero. Such $t_n$ exists for sufficiently large $n$ as Lemma~\ref{lem:high-prob-good-translation} also shows that $\lim_{n\to\infty} \Pr\{ T_n \in \cA_n \} = 1$. 
From now on, we use the fixed translation $t_n$ as part of the code description. 

\underline{\textit{Rate.}} Given shared random seed $K = k$, let $J$ index the countable lattice points in the coset $\Lambda_1 + \bs_k + t_n$. 
Then $J$ and $L$ determine each other when $K$ is known, so $H(J \mid K) = H(L_{t_n} \mid K)$. 
By the conditional source coding theorem, a prefix code can be adopted with
\begin{equation}
    r_n(t_n) \le \frac 1n \E[l_K(J)] \le r_n(t_n) + \frac 1n \le R + \epsilon^{\prime\prime}_n + \frac 1n. 
\end{equation}
For common randomness, 
\begin{equation}
    \frac 1n \log_2|\cK| = c_n \le C + \varepsilon_{C,n},
\end{equation}
where $\varepsilon_{C,n}$ is characterized in Lemma~\ref{lem:average}. 
Both error sequences vanish. Thus,
\begin{equation}
    \lim_{n\to\infty} \frac 1n \E[l_K(J)] = R, \quad \lim_{n\to\infty} \frac 1n \log_2|\cK| = C. 
\end{equation}
If common randomness constraint $C = 0$, the equal-lattice choice gives $M = 1$ and $\log_2|\cK| = 0$ exactly. 
This gives the rate achievability. 

\underline{\textit{Perception.}} With received $J$, the decoder can recover $L_{t_n}$ losslessly. 
The decoder first forms the MMSE estimate
\begin{equation}
    \tilde X^n \triangleq \E[X^n \mid L_{t_n}, K].
\end{equation}
Next, on receiving $L_{t_n}$, the decoder uses private randomness to sample $Z^n_{t_n}$ from the virtual posterior in \cref{eq:inverse-density}, i.e.,
\begin{equation}
    f_{Z^n_{t_n} | L_{t_n}}( \bz | \ell) = \frac{ g_{\sigma^2,n}(\bz)\ind \{\beta \bz \in \ell + \cV_2 \} }{ V(\Lambda_2) f_2(\ell) }
\end{equation}
Lemma~\ref{lem:average} gives $\frac 1n \KL(p_{Z^n_{t_n}} \| g_{\sigma^2,n} ) = k_n(t_n)$. 
The posterior output $Z^n_{t_n}$ is generally not exactly Gaussian because it is fed the operational lattice probabilities $p_{t_n}$. 
To obtain the exactly Gaussian distribution, let $\bar X^n \sim \cN(0, \sigma^2 I_n)$ and take a joint coupling of $(Z^n_{t_n}, \bar X^n)$ that attains $\W^2(p_{Z^n_{t_n}}, g_{\sigma^2, n})$. 
Implement the conditional distribution $p_{\bar X^n \mid Z^n_{t_n}}$ at the decoder as a marginal correction. 
This is determined by the fixed source statistics and requires no observation of $X^n$. 
By Talagrand's inequality in \cref{eq:T2},
\begin{equation}
    \frac 1n \E[\|\bar X^n - Z^n_{t_n} \|^2] = \frac 1n \W^2(p_{Z^n_{t_n}}, g_{\sigma^2,n}) \le 2\sigma^2 k_n(t_n) \le 2\sigma^2 \epsilon_n,
\end{equation}
where the second inequality comes from Lemma~\ref{lem:high-prob-good-translation} and $\epsilon_n \to 0$. 
Thus the correction cost also tends to zero. 
The two decoder operations use only decoder-side randomness and satisfy the Markov chain:
\begin{equation}
    X^n - (J, K) - Z^n_{t_n} - \bar X^n.
    \label{eq:generator-markov-chain}
\end{equation}
With the interpolation formulation in \cref{eq:interpolation}, the decoder finally reconstructs $\hat X^n$. 
Consider the coupling of $(\hat X^n, \bar X^n)$. Since $\bar X^n$ has exactly the source Gaussian distribution, we have
\begin{align}
    \frac 1n \W^2(p_{\hat X^n}, g_{\sigma^2,n}) &\le \frac 1n \E[\|\hat X^n - \bar X^n \|^2] \\
    &= \frac 1n \E[\| (1 - \lambda(P)) (\tilde X^n - \bar X^n) \|^2] \\
    &= \frac{(1 - \lambda(P))^2}{n} \E[\| \tilde X^n - \bar X^n \|^2].
    \label{eq:perception-upper-bound}
\end{align}
Therefore, the perceptual quality is bounded by the distortion between the perfect Gaussian reconstruction $\bar X^n$ and MMSE estimate $\tilde X^n$. 
In addition, the Wasserstein triangle inequality implies
\begin{align}
    \frac{1}{\sqrt{n}}\W(p_{\tilde X^n}, g_{\sigma^2, n}) &\le \frac{1}{\sqrt{n}} \W(p_{\tilde X^n}, p_{\hat X^n}) + \frac{1}{\sqrt{n}} \W(p_{\hat X^n}, g_{\sigma^2,n}) \\
    &\le \sqrt{\frac 1n \E[\| \tilde X^n - \hat X^n \|^2]} + \frac{1}{\sqrt{n}} \W(p_{\hat X^n}, g_{\sigma^2,n}) \\
    &= \lambda(P)\sqrt{\frac{1}{n} \E[\|\tilde X^n - \bar X^n\|^2] } + \frac{1}{\sqrt{n}} \W(p_{\hat X^n}, g_{\sigma^2,n}).
\end{align}
Thus,
\begin{equation}
    \biggl[ \frac{1}{\sqrt{n}}\W(p_{\tilde X^n}, g_{\sigma^2, n}) - \lambda(P)\sqrt{\frac{1}{n} \E[\|\tilde X^n - \bar X^n\|^2] } \biggr]^2_+ \le \frac 1n \W^2(p_{\hat X^n}, g_{\sigma^2,n}) \le \frac{(1 - \lambda(P))^2}{n} \E[\| \tilde X^n - \bar X^n \|^2].
    \label{eq:perception-sandwich}
\end{equation}
Now, It suffices to analyze $\E[\| \tilde X^n - \bar X^n\|^2]$ and $\W(p_{\tilde X^n}, g_{\sigma^2,n})$.
Recall that expanding the source-to-lattice distortion $d_n(t_n)$ yields
\begin{equation}
    d_n(t_n) = \frac 1n \E[\|X^n - L_{t_n} \|^2] = \frac 1n \E[\|X^n - \tilde X^n \|^2] + \frac 1n \E[\|\tilde X^n - L_{t_n} \|^2].
    \label{eq:source-to-lattice-distortion}
\end{equation}
As shown in proof of Lemma~\ref{lem:high-prob-good-translation}, for $t_n \in \cA_n$, \cref{eq:mmse-estimation-to-d0,eq:mmse-estimation-lattice-vanish,eq:definition-final-good-set} give
\begin{align}
    \left| \frac 1n \E[\|X^n - \tilde X^n \|^2] - d_0 \right| \le \epsilon^{\prime\prime\prime}_n, 
    \quad \frac 1n \E[\|\tilde X^n - L_{t_n}\|^2] \le \epsilon^{\prime\prime\prime}_n, 
    \quad \left| \frac 1n \E[\| Z^n_{t_n} - L_{t_n} \|^2] - d_1 \right| \le \epsilon^{(4)}_n,
\end{align}
where $\epsilon_n, \epsilon^{\prime\prime\prime}_n, \epsilon^{(4)}_n \to 0$. 
By the triangle inequality, \cref{eq:generator-markov-chain,eq:source-to-lattice-distortion}, we have
\begin{align}
    \frac1n\E [\| \bar X^n-\tilde X^n \|^2] &= \frac1n \E[\| (\bar X^n - Z^n_{t_n}) + (Z^n_{t_n} - L_{t_n}) + (L_{t_n} - \tilde X^n) \|^2 ] \\
    &\le \left( \sqrt{ \frac1n\E [\| \bar X^n - Z^n_{t_n} \|^2] }
        + \sqrt{ \frac1n\E [ \| Z^n_{t_n} - L_{t_n} \|^2 ] }
        + \sqrt{ \frac1n\E [ \| L_{t_n} - \tilde X^n \|^2 ] } \right)^2 \\
    &\le \left( \sqrt{ 2\sigma^2 \epsilon_n } + \sqrt{d_1 + \epsilon^{(4)}_n} + \sqrt{ \epsilon^{\prime\prime\prime}_n } \right)^2 \\
    &= d_1 + \epsilon_{G,n}.
    \label{eq:generator-cost}
\end{align}
Here, define the nonnegative remainder
\begin{equation}
    \epsilon_{G,n}\triangleq
    \left(\sqrt{2\sigma^2\epsilon_n}+\sqrt{d_1+\epsilon_n^{(4)}}
        +\sqrt{\epsilon_n^{\prime\prime\prime}}\right)^2-d_1\longrightarrow0.
    \label{eq:generator-cost-remainder}
\end{equation}
Thus the normalized cost is at most $d_1+o(1)$.
By \cref{eq:mmse-source-w2-lower-bound-n}, we further have
\begin{equation}
    d_1(R + \epsilon^{\prime\prime}_n, C + \varepsilon_{C,n}) \le \frac 1n \W^2(p_{\tilde X^n}, g_{\sigma^2, n}) \le \frac 1n \E[\|\bar X^n - \tilde X^n \|^2] \le d_1 + \epsilon_{G,n},
\end{equation}
This implies $\W^2(p_{\tilde X^n}, g_{\sigma^2,n})/n \to d_1$ and $\E[\|\bar X^n - \tilde X^n\|^2]/n \to d_1$. 
Then for the upper bound in \cref{eq:perception-sandwich},
\begin{align}
    \limsup_{n\to\infty} \frac 1n \W^2(p_{\hat X^n}, g_{\sigma^2, n}) &\le \lim_{n\to\infty} \frac{(1 - \lambda(P))^2}{n} \E[\|\bar X^n - \tilde X^n \|^2] \\
    &= (1 - \lambda(P))^2 d_1.
    \label{eq:perception-limsup}
\end{align}
And for the lower bound in \cref{eq:perception-sandwich},
\begin{align}
    \liminf_{n\to\infty} \frac 1n \W^2(p_{\hat X^n}, g_{\sigma^2, n}) &\ge \lim_{n\to\infty} \biggl[ \frac{1}{\sqrt{n}}\W(p_{\tilde X^n}, g_{\sigma^2, n}) - \lambda(P)\sqrt{\frac{1}{n} \E[\|\tilde X^n - \bar X^n\|^2] } \biggr]^2_+ \\
    &= (1 - \lambda(P))^2 d_1.
    \label{eq:perception-liminf}
\end{align}
Here, if $P < d_1$, then $(1 - \lambda(P))^2 = P/d_1$. If $P \ge d_1$, then $\lambda(P) = 0$. 
Therefore $(1 - \lambda(P))^2d_1 = \min\{P, d_1\} \le P$. 
Combining \cref{eq:perception-limsup,eq:perception-liminf} gives
\begin{equation}
    \lim_{n\to\infty} \frac 1n \W^2(p_{\hat X^n}, g_{\sigma^2, n}) = \min\{P, d_1\} \le P
\end{equation}
For $P = 0$, $\hat X^n = \bar X^n$, so the reconstruction is exactly Gaussian. This proves the perception achievability.

\underline{\textit{Distortion.}} The decoder operations satisfy the Markov chain in \cref{eq:generator-markov-chain}. 
Since $\E[X^n-\tilde X^n\mid J,K]=0$, conditional independence makes the cross term vanish. Thus expanding the reconstruction distortion gives
\begin{align}
    \frac 1n \E[\| X^n - \hat X^n \|^2] &= \frac 1n \E[\| (X^n - \tilde X^n) - \lambda(P)(\bar X^n - \tilde X^n) \|^2] \\
    &= \frac 1n \E[\| X^n - \tilde X^n \|^2] + \frac{\lambda(P)^2}{n} \E[\| \bar X^n - \tilde X^n \|^2] \\
    &\le d_0 + \epsilon^{\prime\prime\prime}_n + \lambda(P)^2(d_1 + \epsilon_{G,n}) \\
    &= d_0 + \lambda(P)^2d_1 + \epsilon_n^{\prime\prime\prime}+\lambda(P)^2\epsilon_{G,n} \\
    &= D(R, C, P) + \epsilon_n^{\prime\prime\prime}+\lambda(P)^2\epsilon_{G,n}.
\end{align}
The last two terms vanish for every fixed $P\ge0$. 
This gives the distortion achievability. 

\paragraph{Step 2. Converse} Consider any sequence of codes satisfying the communication-rate, common-randomness-rate, and perception constraints asymptotically.
For an arbitrary $\epsilon>0$, all sufficiently large blocklengths satisfy
\begin{equation}
    \frac1n\E[l_K(J)]\le R+\epsilon,\qquad
    \frac1n\log_2|\cK|\le C+\epsilon,\qquad
    \frac1n\W^2(p_{\hat X^n},g_{\sigma^2,n})\le P+\epsilon.
\end{equation}
Lemma~\ref{prop:converse} therefore gives
\begin{equation}
    \frac1n\E[\|X^n-\hat X^n\|^2]\ge D(R+\epsilon,C+\epsilon,P+\epsilon).
\end{equation}
Taking the lower limit in $n$ and then letting $\epsilon\downarrow0$, continuity of the Gaussian DRCP function in \cref{eq:target} yields
\begin{equation}
    \liminf_{n\to\infty}\frac1n\E[\|X^n-\hat X^n\|^2]\ge D(R,C,P).
\end{equation}
The constructed sequence satisfies the three asymptotic resource constraints by Step~1, so this lower bound applies to it.
Combining it with the distortion upper bound, for every fixed $P\ge0$, the squeeze theorem proves
\begin{equation}
    \lim_{n\to\infty}\frac1n\E[\|X^n-\hat X^n\|^2]=D(R,C,P).
\end{equation}
This completes the proof.
\end{proof}

\section{Proof of Theorem~\ref{thm:uniform-extension}}
\label{app-sec:uniform-proof}
Fix $0<R<\infty$ and $0\le C<\infty$, and write $d_0=d_0(R)$ and $d_1=d_1(R,C)$ throughout this appendix.
Also define $v \triangleq \sigma^2 2^{-2(R+C)}$. 
We first compare the virtual posterior with the Gaussian backward channel in Section~\ref{sec:uniform-extension}, then replace its Gaussian noise by either prescribed uniform noise, and finally analyze the interpolation decoder.

\subsection{Conditional relative-entropy comparison and design translation}
\label{subsec:uniform-conditional-KL}
For a fixed translation $t_n$, retain the operational lattice PMF $p_{t_n}$, the virtual lattice PMF $v_{t_n}$, and the auxiliary stochastic-inverse output $Z_{t_n}^n$ defined in \cref{eq:inverse-density}.
Write its conditional density as
\begin{equation}
    f_{Z^n \mid L_{t_n}}(\by\mid\ell)
    =\frac{g_{\sigma^2,n}(\by)}{v_{t_n}(\ell)}
      \ind\{\beta\by\in\ell+\cV_2\},
    \qquad \ell\in\Lambda_2+t_n.
    \label{eq:uniform-analysis-kernel}
\end{equation}
In this section, it defines only a comparison distribution. Define the conditional relative entropy
\begin{equation}
    \eta_n(t_n)\triangleq\frac1n\sum_{\ell\in\Lambda_2+t_n}p_{t_n}(\ell)
       \KL\!\left(f_{Z^n \mid L_{t_n}}(\cdot\mid\ell)
                  \,\middle\|\,\cN(\rho\ell,vI_n)\right).
    \label{eq:uniform-eta-definition}
\end{equation}
Relative entropy is measured in nats. The discrete entropies and rates are measured in bits.
At a fixed blocklength, let $r_{2,n}^{\mathrm{cov}}<\infty$ satisfy $\cV_2\subseteq B_n(r_{2,n}^{\mathrm{cov}})$.
The support of the stochastic inverse sampling distribution gives
\begin{equation}
    \|Z_{t_n}^n\|^2\le\frac2{\beta^2}
       \left(\|L_{t_n}\|^2+(r_{2,n}^{\mathrm{cov}})^2\right).
\end{equation}
Furthermore, using $\theta_2=\beta^2\sigma^2$, Jensen's inequality and symmetry of the cell give
\begin{equation}
    v_{t_n}(\ell)=\int_{\cV_2}g_{\theta_2,n}(\ell-\be)\,d\be
       \ge\frac{V(\Lambda_2)}{(2\pi\theta_2)^{n/2}}
          \exp\!\left(-\frac{\|\ell\|^2+(r_{2,n}^{\mathrm{cov}})^2}{2\theta_2}\right).
\end{equation}
Thus $-\ln v_{t_n}(\ell)$ is bounded above by a finite constant plus a constant multiple of $\|\ell\|^2$.
The finite second moment of $L_{t_n}$ ensures that the moment and log-density integrations below are finite.

\begin{lemma}[Conditional Gaussian comparison]\label{lem:uniform-conditional-KL}
For every fixed $n$ and $t_n$,
\begin{equation}
\begin{aligned}
    \eta_n(t_n)= (r_n(t_n) + c_n)\ln2 + \frac12 \ln\frac v{\sigma^2} + k_n(t_n) + \frac{\E[\|Z_{t_n}^n-\rho L_{t_n}\|^2]}{2nv} -\frac{\E[\|Z_{t_n}^n\|^2]}{2n\sigma^2},
\end{aligned}
    \label{eq:uniform-eta-identity}
\end{equation}
where $c_n=n^{-1}\log_2M$.
\end{lemma}
\begin{proof}
For $\by$ in the support of $f_{Z^n \mid L_{t_n}}(\cdot\mid\ell)$, the ratio of the two conditional densities satisfies
\begin{align}
    \ln\frac{f_{Z^n \mid L_{t_n}}(\by\mid\ell)}{g_{v,n}(\by-\rho\ell)}
      &=\ln g_{\sigma^2,n}(\by)-\ln v_{t_n}(\ell)-\ln g_{v,n}(\by-\rho\ell)\nonumber\\
      &=-\ln v_{t_n}(\ell)+\frac n2\ln\frac v{\sigma^2}
          +\frac{\|\by-\rho\ell\|^2}{2v}-\frac{\|\by\|^2}{2\sigma^2}.
    \label{eq:uniform-conditional-log-ratio}
\end{align}
First integrate over $f_{Z^n \mid L_{t_n}}(\by\mid\ell)\,d\by$, and then average over the operational lattice probability $p_{t_n}(\ell)$. This gives
\begin{equation}
    n\eta_n(t_n)=-\sum_\ell p_{t_n}(\ell)\ln v_{t_n}(\ell)
       +\frac n2\ln\frac v{\sigma^2}
       +\frac{\E[\|Z_{t_n}^n-\rho L_{t_n}\|^2]}{2v}
       -\frac{\E[\|Z_{t_n}^n\|^2]}{2\sigma^2}.
    \label{eq:uniform-eta-before-entropy}
\end{equation}
The first term can be written as
\begin{align}
    -\sum_\ell p_{t_n}(\ell)\ln v_{t_n}(\ell)
       &=-\sum_\ell p_{t_n}(\ell)\ln p_{t_n}(\ell)
          +\sum_\ell p_{t_n}(\ell)\ln\frac{p_{t_n}(\ell)}{v_{t_n}(\ell)}\nonumber\\
       &=H(L_{t_n})\ln2+\KL(p_{t_n}\|v_{t_n}).
    \label{eq:uniform-cross-entropy}
\end{align}
For fixed $t_n$, each lattice point belongs to exactly one operational coset.
Hence the random seed $K$ is determined by $L_{t_n}$, and
\begin{align}
    H(L_{t_n})&=H(L_{t_n},K)=H(L_{t_n}\mid K)+H(K)\nonumber\\
       &=nr_n(t_n)+\log_2M=n(r_n(t_n)+c_n).
    \label{eq:uniform-lattice-entropy}
\end{align}
Substitute these expressions into \cref{eq:uniform-eta-before-entropy}, use $\KL(p_{t_n}\|v_{t_n})=nk_n(t_n)$, and divide by $n$.
This proves \cref{eq:uniform-eta-identity}.
\end{proof}

\begin{lemma}[Design translation for the private-noise decoder]\label{lem:uniform-translation}
Let $\cA_n$ be the good sets in Lemma~\ref{lem:high-prob-good-translation}.
For every $\epsilon>0$ and all sufficiently large $n$,
\begin{equation}
    \Pr\{T_n\in\cA_n\}\ge1-\epsilon,\qquad
    \sup_{t_n\in\cA_n}\eta_n(t_n)\le\epsilon,\qquad
    \sup_{t_n\in\cA_n}\left|\frac1n\E[\|L_{t_n}\|^2]-q\right|\le\epsilon.
    \label{eq:uniform-good-set}
\end{equation}
Thus the same good sets support both uniform-noise choices and every perception budget.
\end{lemma}
\begin{proof}
All convergence statements in this proof are uniform over $t_n\in\cA_n$.
Lemma~\ref{lem:high-prob-good-translation} gives
\begin{equation}
    r_n(t_n)\to R,\qquad d_n(t_n)\to d_0,\qquad
    k_n(t_n)\to0,\qquad b_n(t_n)\to d_1.
    \label{eq:uniform-recalled-selection}
\end{equation}
We first derive the moment limits needed in \cref{eq:uniform-eta-identity}.
Let $\tilde X^n_{t_n}=\E[X^n\mid L_{t_n},K]$.
By MMSE orthogonality and \cref{eq:mmse-estimation-to-d0},
\begin{equation}
    \frac1n\E[\|\tilde X^n_{t_n}\|^2]
       =\sigma^2-\frac1n\E[\|X^n-\tilde X^n_{t_n}\|^2]
       \to \sigma^2-d_0=q.
\end{equation}
The reverse triangle inequality in $L^2$ and \cref{eq:mmse-estimation-lattice-vanish} give
\begin{equation}
    \left|\sqrt{\frac1n\E[\|L_{t_n}\|^2]}
          -\sqrt{\frac1n\E[\|\tilde X^n_{t_n}\|^2]}\right|
       \le\sqrt{\frac1n\E[\|L_{t_n}-\tilde X^n_{t_n}\|^2]}
       \le\sqrt{\epsilon_n^{\prime\prime\prime}}\to 0.
\end{equation}
Consequently, $n^{-1}\E[\|L_{t_n}\|^2]\to q$.
Similarly, \cref{eq:inverse-KL-W} implies
\begin{equation}
    \left|\sqrt{\frac1n\E[\|Z_{t_n}^n\|^2]}-\sigma\right|
       \le\frac1{\sqrt n}\W(p_{Z_{t_n}^n},g_{\sigma^2,n})
       \le\sqrt{2\sigma^2k_n(t_n)}\to 0.
\end{equation}
Using the definition of $b_n(t_n)$, we therefore obtain
\begin{align}
    \frac1n\E[\ip{L_{t_n}}{Z_{t_n}^n}]
       &=\frac12\left(\frac1n\E[\|L_{t_n}\|^2]
          +\frac1n\E[\|Z_{t_n}^n\|^2]-b_n(t_n)\right)\nonumber\\
       &\to \frac{q+\sigma^2-d_1}{2}=\beta\sigma^2.
    \label{eq:uniform-recalled-moments}
\end{align}
Thus
\begin{align}
    \frac1n\E[\|Z_{t_n}^n-\rho L_{t_n}\|^2]
       &=\frac1n\E[\|Z_{t_n}^n\|^2]
          +\frac{\rho^2}{n}\E[\|L_{t_n}\|^2]
          -\frac{2\rho}{n}\E[\ip{L_{t_n}}{Z_{t_n}^n}]\nonumber\\
       &\to  \sigma^2+\rho^2q-2\rho\beta\sigma^2=v,
\end{align}
where $\rho q=\beta\sigma^2$ and $\rho^2q=\sigma^2-v$.
The remaining constant terms in \cref{eq:uniform-eta-identity} also cancel because
\begin{equation}
    (R+C)\ln2+\frac12\ln\frac v{\sigma^2}=0.
\end{equation}
Since $c_n\to C$, substitution into \cref{eq:uniform-eta-identity} proves
$\sup_{t_n\in\cA_n}\eta_n(t_n)\to0$.
Together with the lattice second-moment limit and the probability bound in Lemma~\ref{lem:high-prob-good-translation}, this gives \cref{eq:uniform-good-set}.
The sets are unchanged and their defining quantities do not depend on $P$ or the private-noise distribution.
\end{proof}

\subsection{Private-noise approximation and uniform-noise choices}
\label{subsec:uniform-transport-bridge}
For a centered private noise $N^n$ with finite second moment, independent of $(X^n,K,L_{t_n})$, write
\begin{equation}
    e_{N,n} \triangleq \frac1{\sqrt n}\W(p_{N^n},g_{v,n}).
    \label{eq:uniform-noise-distance}
\end{equation}
Besides the actual output $W_{t_n}^n=\rho L_{t_n}+N^n$, introduce the auxiliary Gaussian-noise output
\begin{equation}
    V_{t_n}^n = \rho L_{t_n}+G^n, \qquad G^n \sim \cN(0, vI_n), \qquad G^n\indep L_{t_n}.
    \label{eq:uniform-gaussian-comparison}
\end{equation}

\begin{lemma}[Private-noise perception bound]
\label{lem:uniform-transport-bridge}
At every fixed $n$ and $t_n$,
\begin{equation}
    \frac1{\sqrt n}\W(p_{W_{t_n}^n}, g_{\sigma^2,n}) \le e_{N,n} + \sqrt{2v\eta_n(t_n)} + \sqrt{2\sigma^2k_n(t_n)}.
    \label{eq:uniform-perception-pointwise}
\end{equation}
\end{lemma}

\begin{proof}
For each received $\ell$, apply the Gaussian Talagrand inequality \cref{eq:T2} with reference $\cN(\rho\ell,vI_n)$. 
Translation of both distributions does not change either Wasserstein distance or relative entropy, so
\begin{equation}
    \W^2 (f_{Z^n \mid L_{t_n}}(\cdot\mid\ell), \cN(\rho\ell,vI_n) ) \le 2v\KL (f_{Z^n \mid L_{t_n}}(\cdot\mid\ell) \,\|\, \cN(\rho\ell,vI_n) ).
\end{equation}
Choose an optimal quadratic coupling for each of these pairs of conditional distributions. 
Both have finite second moments. 
Since the lattice is countable, combine these couplings by first drawing $\ell$ with probability $p_{t_n}(\ell)$ and then drawing from the selected conditional coupling. Its marginals are the inverse-output distribution $P_{Z_{t_n}^n}$ and the Gaussian-noise output distribution $P_{V_{t_n}^n}$. Therefore,
\begin{align}
    \W^2(P_{Z_{t_n}^n},P_{V_{t_n}^n})
      &\le   \sum_\ell p_{t_n}(\ell) \W^2 (f_{Z^n \mid L_{t_n}}(\cdot\mid\ell), \cN(\rho\ell,vI_n) ) \\
      &\le 2v\sum_\ell p_{t_n}(\ell) \KL (f_{Z^n \mid L_{t_n}}(\cdot\mid\ell) \,\|\, \cN(\rho\ell,vI_n) ) \\
      &= 2v n \eta_n(t_n).
    \label{eq:uniform-inverse-gaussian-bound}
\end{align}
Take an optimal coupling $(\tilde N^n, \tilde G^n)$ of $p_{N^n}$ and $g_{v,n}$, independently of $L_{t_n}$. 
Adding the same $\rho L_{t_n}$ to the two coordinates gives a coupling of the two affine outputs. 
Their difference remains $\tilde N^n - \tilde G^n$, so
\begin{align}
    \W^2(p_{W_{t_n}^n}, p_{V_{t_n}^n}) &\le \E[\| \tilde N^n - \tilde G^n \|^2] \\
      &=\W^2(p_{N^n},g_{v,n}) = ne_{N,n}^2.
    \label{eq:uniform-gaussian-noise-bound}
\end{align}
The coupling is only for analysis. The actual decoder generates its prescribed independent noise $N^n$.
The inverse-output identity and its Gaussian transportation bound, established in Lemma~\ref{lem:average}, give
\begin{equation}
    \frac1{\sqrt n}\W(p_{Z_{t_n}^n},g_{\sigma^2,n}) \le\sqrt{2\sigma^2k_n(t_n)}.
\end{equation}
Use the triangle inequality through the Gaussian-noise and inverse-output distributions:
\begin{align}
    \W(p_{W_{t_n}^n},g_{\sigma^2,n}) \le \W(p_{W_{t_n}^n}, p_{V_{t_n}^n}) + \W(p_{V_{t_n}^n}, p_{Z_{t_n}^n}) + \W(p_{Z_{t_n}^n}, g_{\sigma^2,n}).
\end{align}
Divide by $\sqrt n$ and substitute the preceding bounds to prove \cref{eq:uniform-perception-pointwise}.
\end{proof}

\paragraph*{Two uniform-noise choices}\label{subsec:uniform-noise-choices}
\begin{lemma}[Uniform private noise]
\label{lem:uniform-noise-choices}
Both noise choices in \cref{eq:uniform-private-voronoi,eq:uniform-private-ball} are centered and satisfy
\begin{equation}
    \frac1{\sqrt n}\W(p_{N^n},g_{v,n}) = e_{N,n}\le\varepsilon_{N,n}, \qquad \lim_{n\to\infty}\varepsilon_{N,n} = 0,
    \label{eq:uniform-noise-upper-bound}
\end{equation}
where an explicit choice is
\begin{equation}
    \varepsilon_{N,n}=
    \begin{cases}
       \displaystyle \frac{\omega_{2,n}}{\sqrt\alpha}, & N^n=E_2^n/\sqrt\alpha,\\
       \displaystyle \sqrt{\frac vn} \left(\sqrt2+\frac2{\sqrt{n+4}}\right), & N^n\sim\Unif(B_n(\sqrt{(n+2)v})).
    \end{cases}
    \label{eq:uniform-noise-explicit-errors}
\end{equation}
If $\nu_n \triangleq \frac{1}{n} \E[\| N^n \|^2]$, then
\begin{equation}
    |\nu_n - v| \le\varepsilon_{\nu,n} \triangleq\varepsilon_{N,n} (2\sqrt v+\varepsilon_{N,n}), \qquad \lim_{n\to\infty} \varepsilon_{\nu,n} = 0.
    \label{eq:uniform-noise-moment-error}
\end{equation}
For Voronoi noise, the exact second moment is $\nu_n = s_{2,n}/\alpha$. For ball noise, it is $\nu_n = v$.
\end{lemma}

\begin{proof}
\textbf{Voronoi noise.}
Symmetry of the centered Voronoi cell gives $\E[N^n] = 0$. By scaling a Wasserstein coupling and using $\alpha v=\tau_2$,
\begin{align}
    e_{N,n} = \frac1{\sqrt{\alpha n}} \W(u_{2,n}, g_{\alpha v,n}) =\frac1{\sqrt{\alpha n}}\W(u_{2,n}, g_{\tau_2,n})
       \le\frac{\omega_{2,n}}{\sqrt\alpha},
\end{align}
where the final inequality is from Lemma~\ref{lem:noise}. 
The noise moment is $\nu_n = s_{2,n}/\alpha$.

\textbf{Uniform-ball noise.}
Let $r_{B,n} \triangleq \sqrt{(n+2)v}$ and $R_N = \|N^n\|$. 
The ball is symmetric, so $\E N^n=0$. Since ball volume scales as the $n$th power of its radius, for $0\le r\le r_{B,n}$,
\begin{equation}
    \Pr\{R_N\le r\}
       =\left(\frac r{r_{B,n}}\right)^n.
\end{equation}
Its radial density is $nr^{n-1}/r_{B,n}^n$. For every $k>0$,
\begin{align}
    \E[R_N^k]
       &=\int_0^{r_{B,n}}
             r^k\frac{nr^{n-1}}{r_{B,n}^n}\,dr
        =\frac{n}{n+k}r_{B,n}^k.
\end{align}
Taking $k=2$ and $k=4$ gives
\begin{equation}
    \E[R_N^2]=nv,\qquad
    \E[R_N^4]=\frac{n(n+2)^2}{n+4}v^2.
\end{equation}
Therefore
\begin{equation}
    \E[(R_N^2-nv)^2]
      =\left(\frac{n(n+2)^2}{n+4}-n^2\right)v^2
      =\frac{4nv^2}{n+4}.
    \label{eq:uniform-ball-radius-error}
\end{equation}

For $G^n\sim\cN(0,vI_n)$ and $R_G=\|G^n\|$, independence of its coordinates and $\E[G_i^4] = 3v^2$ give
\begin{equation}
    \E[R_G^2]=nv,\qquad
    \E[(R_G^2-nv)^2]=2nv^2.
\end{equation}
Both the uniform-ball distribution and the isotropic Gaussian distribution have uniform direction on the unit sphere, independent of their radius. This follows by expressing their radial densities in polar coordinates. We may thus couple them using the same uniform direction $\Theta$, independent of radii with the specified laws:
\[
    N^n=R_N\Theta,\qquad G^n=R_G\Theta.
\]
Their squared difference is $(R_N-R_G)^2$. For $n=1$, the uniform direction is a symmetric random sign, and the same argument applies.

For every $r\ge0$,
\begin{equation}
    (r-\sqrt{nv})^2
      =\frac{(r^2-nv)^2}{(r+\sqrt{nv})^2}
      \le\frac{(r^2-nv)^2}{nv}.
\end{equation}
Consequently,
\begin{equation}
    \E[(R_N-\sqrt{nv})^2]\le\frac{4v}{n+4},
    \qquad
    \E[(R_G-\sqrt{nv})^2]\le2v.
\end{equation}
The triangle inequality in $L^2$ gives
\begin{align}
    \W(P_{N^n},g_{v,n})
       &\le\sqrt{\E[(R_N-R_G)^2]}\nonumber\\
       &\le\sqrt{\E[(R_N-\sqrt{nv})^2]}
           +\sqrt{\E[(R_G-\sqrt{nv})^2]}\nonumber\\
       &\le\frac{2\sqrt v}{\sqrt{n+4}}+\sqrt{2v}.
\end{align}
Dividing by $\sqrt n$ proves the second case of \cref{eq:uniform-noise-explicit-errors}.

\textbf{Second-moment error.}
For any coupling of $N^n$ and $G^n\sim g_{v,n}$, the reverse triangle inequality in $L^2$ gives
\begin{equation}
    \left|\sqrt{\nu_n}-\sqrt v\right|
       \le\sqrt{\frac1n\E\|N^n-G^n\|^2}.
\end{equation}
Minimize over couplings and use \cref{eq:uniform-noise-upper-bound}. Then
\[
    |\sqrt{\nu_n}-\sqrt v|\le\varepsilon_{N,n},
    \qquad
    \sqrt{\nu_n}+\sqrt v\le2\sqrt v+\varepsilon_{N,n}.
\]
Multiplying these inequalities proves \cref{eq:uniform-noise-moment-error}. All displayed error bounds vanish by quantization goodness and elementary limits.
\end{proof}

\subsection{Proof of Theorem~\ref{thm:uniform-extension}}
\begin{proof}
For all sufficiently large $n$, choose any deterministic $t_n\in\cA_n$ from Lemma~\ref{lem:uniform-translation} and fix it as part of the code description.
The choice is independent of $P$ and works for either noise distribution.
We use the encoder in \cref{eq:uniform-encoder} and the interpolation decoder in \cref{eq:uniform-interpolation}.

\underline{\textit{Rate and common randomness.}}
The encoder and its conditional prefix code are unchanged. As in the proof of Theorem~\ref{thm:main},
\begin{equation}
    r_n(t_n)\le\frac1n\E[l_K(J)]<r_n(t_n)+\frac1n,
    \qquad \frac1n\log_2|\cK|=c_n.
\end{equation}
Since $r_n(t_n)\to R$ and $c_n\to C$, both rates converge to their prescribed values.
For $C=0$, take the two lattices equal and the seed set has size one exactly.

\underline{\textit{Private-noise generator.}}
Let $W^n=\rho L_{t_n}+N^n$, with $N^n$ independent of $(X^n,K,L_{t_n})$.
Lemmas~\ref{lem:uniform-translation} and~\ref{lem:uniform-noise-choices}, together with \cref{eq:uniform-perception-pointwise}, give
\begin{equation}
    \frac1{\sqrt n}\W(p_{W^n},g_{\sigma^2,n})
       \le\varepsilon_{N,n}+\sqrt{2v\eta_n(t_n)}
          +\sqrt{2\sigma^2k_n(t_n)}\longrightarrow0.
    \label{eq:uniform-generator-convergence}
\end{equation}
The zero mean and independence of $N^n$ also give
\begin{align}
    \frac1n\E[\|W^n-L_{t_n}\|^2]
       &=(\rho-1)^2\frac1n\E[\|L_{t_n}\|^2]
          +\frac1n\E[\|N^n\|^2]\nonumber\\
       &\longrightarrow(\rho-1)^2q+v
        =\sigma^2+q-2\beta\sigma^2=d_1.
    \label{eq:uniform-generator-cost}
\end{align}

\underline{\textit{Perception.}}
Set $\tilde X^n=\E[X^n\mid L_{t_n},K]$.
The triangle inequality and \cref{eq:mmse-source-w2-lower-bound-n} imply
\begin{align}
    \frac1{\sqrt n}\W(p_{L_{t_n}},g_{\sigma^2,n})
       &\ge\frac1{\sqrt n}\W(p_{\tilde X^n},g_{\sigma^2,n})
          -\sqrt{\frac1n\E[\|L_{t_n}-\tilde X^n\|^2]}\nonumber\\
       &\ge\sqrt{d_1(R+\epsilon_n^{\prime\prime},C+\varepsilon_{C,n})}
          -\sqrt{\epsilon_n^{\prime\prime\prime}}.
\end{align}
On the other hand, coupling $L_{t_n}$ with $W^n$ gives
\begin{equation}
    \frac1{\sqrt n}\W(p_{L_{t_n}},g_{\sigma^2,n})
       \le\sqrt{\frac1n\E[\|L_{t_n}-W^n\|^2]}
          +\frac1{\sqrt n}\W(p_{W^n},g_{\sigma^2,n}).
\end{equation}
Both bounds converge to $\sqrt{d_1}$, so
\begin{equation}
    \frac1{\sqrt n}\W(p_{L_{t_n}},g_{\sigma^2,n})\longrightarrow\sqrt{d_1}.
    \label{eq:uniform-lattice-perception}
\end{equation}
For a fixed $P\ge0$, write $\lambda=\lambda(P)$.
The actual coupling of $\hat X^{n,\mathrm u}=(1-\lambda)L_{t_n}+\lambda W^n$ with $L_{t_n}$ and $W^n$ yields
\begin{align}
    \frac1{\sqrt n}\W(p_{\hat X^{n,\mathrm u}},g_{\sigma^2,n})
       &\le(1-\lambda)\sqrt{\frac1n\E[\|W^n-L_{t_n}\|^2]}
          +\frac1{\sqrt n}\W(p_{W^n},g_{\sigma^2,n}),\\
    \frac1{\sqrt n}\W(p_{\hat X^{n,\mathrm u}},g_{\sigma^2,n})
       &\ge\frac1{\sqrt n}\W(p_{L_{t_n}},g_{\sigma^2,n})
          -\lambda\sqrt{\frac1n\E[\|W^n-L_{t_n}\|^2]}.
\end{align}
Using \cref{eq:uniform-generator-convergence,eq:uniform-generator-cost,eq:uniform-lattice-perception}, the two bounds converge to $(1-\lambda)\sqrt{d_1}$.
Therefore,
\begin{equation}
    \lim_{n\to\infty}\frac1n\W^2(p_{\hat X^{n,\mathrm u}},g_{\sigma^2,n})
       =(1-\lambda)^2d_1=\min\{P,d_1\}\le P.
    \label{eq:uniform-perception-limit}
\end{equation}
In particular, $P=0$ gives asymptotically perfect perception.

\underline{\textit{Distortion.}}
Since the private noise is independent of $(X^n,K,L_{t_n})$, the Markov chain
$X^n-(L_{t_n},K)-\hat X^{n,\mathrm u}$ holds.
The conditional-mean property then gives the exact orthogonal decomposition
\begin{equation}
    \frac1n\E[\|X^n-\hat X^{n,\mathrm u}\|^2]
       =\frac1n\E[\|X^n-\tilde X^n\|^2]
          +\frac1n\E[\|\tilde X^n-\hat X^{n,\mathrm u}\|^2].
\end{equation}
The first term tends to $d_0$ by \cref{eq:mmse-estimation-to-d0}.
For the second term, use
$\tilde X^n-\hat X^{n,\mathrm u}=(\tilde X^n-L_{t_n})-\lambda(W^n-L_{t_n})$.
The reverse triangle inequality in $L^2$ gives
\begin{equation}
    \left|\sqrt{\frac1n\E[\|\tilde X^n-\hat X^{n,\mathrm u}\|^2]}
       -\lambda\sqrt{\frac1n\E[\|W^n-L_{t_n}\|^2]}\right|
       \le\sqrt{\frac1n\E[\|\tilde X^n-L_{t_n}\|^2]}
       \le\sqrt{\epsilon_n^{\prime\prime\prime}}\longrightarrow0.
\end{equation}
Combining this bound with \cref{eq:uniform-generator-cost}, we obtain
\begin{equation}
    \lim_{n\to\infty}\frac1n\E[\|X^n-\hat X^{n,\mathrm u}\|^2]
       =d_0+\lambda^2d_1=D(R,C,P).
\end{equation}
For the converse part, the finite-block converse in Lemma~\ref{prop:converse} applies to this decoder as well, so the attained limit is the fundamental distortion under the prescribed constraints.
This completes the proof.
\end{proof}

\newpage
\bibliographystyle{plain}
\bibliography{refs}

\end{document}